\documentclass[lettersize,onecolumn]{IEEEtran}
\usepackage{amsmath,amsfonts}
\usepackage{algorithmic}
\usepackage{algorithm}
\usepackage{array}
\usepackage[caption=false,font=normalsize,labelfont=sf,textfont=sf]{subfig}
\usepackage{textcomp}
\usepackage{stfloats}
\usepackage{url}
\usepackage{verbatim}
\usepackage{graphicx}
\usepackage{cite}
\usepackage{amsthm}
\usepackage{amssymb}
\usepackage{mathrsfs}
\usepackage{txfonts}
\usepackage{multirow}
\usepackage{mathtools}
\usepackage{enumerate}
\usepackage{enumitem}
\usepackage{footnote}
\usepackage{xcolor}
\usepackage{bm}
\usepackage[mathscr]{eucal}
\usepackage{pifont}
\usepackage{pgfplots}
\usepackage{braket}
\usepackage{dsfont}
\usepackage{diagbox}
\usepackage{booktabs}
\usepackage{graphics}
\newtheorem{definition}{Definition}
\newtheorem{theorem}{Theorem}
\newtheorem{proposition}{Proposition}

\newtheorem{corollary}{Corollary}
\newtheorem{lemma}{Lemma}

\begin{document}

\title{Collective Advantages and Exact Error Exponents in Quantum State Discrimination with Classically Simulable Measurements}

\author{Yiran Wang, Yongming Li,~\IEEEmembership{Member,~IEEE }
\thanks{Yiran Wang is with the School of Mathematics and Statistics, Shaanxi Normal University, Xi’an 710119, China (e-mail: wangyiran559@163.com).}
\thanks{Yongming Li is with the School of Mathematics and Statistics, Shaanxi Normal University, Xi’an 710119, China (e-mail: liyongm@snnu.edu.cn).}
\thanks{ Corresponding author: Yongming Li.}}



\maketitle

\begin{abstract}
	In quantum state discrimination with multiple copies of an unknown quantum state, one may either perform individual measurements on each copy, possibly adapting subsequent measurements based on previous outcomes, or perform collective measurements jointly on multiple copies. 
	For two commuting quantum states, individual measurements can attain the same minimum error probability as collective measurements when measurements are unrestricted.
	In this paper, we investigate whether this conclusion remains valid when measurements are restricted to classically simulable measurements in the resource theory of magic. 
	We consider the qutrit Strange state and a commuting state $\sigma_q$ with weight $q$ on the Strange state and the remaining weight distributed uniformly over its orthogonal complement. 
	For two copies, we determine the optimal trade-off between the type-I and type-II error probabilities under collective measurements.  
	Furthermore, we prove that collective measurement strategies strictly outperform the optimal adaptive individual strategy on the same $n\geqslant 2$ copies if and only if $1/5<q<1$. 
	Within this parameter range, a strict advantage can already be obtained by performing a collective measurement on only two copies while measuring the remaining copies individually. 
	In the asymptotic regime, we determine the optimal Stein exponent and the optimal average error exponent under equal prior probabilities for collective measurements. 
	The two exponents coincide for all $0\leqslant q\leqslant 1$ and attain their unrestricted values for $q\geqslant 1/2$. 
	Finally, we establish the strong converse exponents for both classes of measurement strategies and prove that, for every finite positive R\'enyi order, the regularized measured R\'enyi divergence under collective measurements equals the optimal Stein exponent. 
\end{abstract}


\section{Introduction}
\IEEEPARstart{I}{n} binary quantum state discrimination, given multiple independent copies of an unknown quantum state, determining a measurement strategy that minimizes the average discrimination error probability is a fundamental problem in quantum information processing \cite{H1969,H1973,BC2009,BK2015}. 
In an individual measurement strategy, only one copy is measured at a time, and subsequent measurements may be chosen adaptively based on previously obtained classical outcomes \cite{H2009}. 
The final decision is then made using the complete measurement record \cite{HBD+2009,HDB+2011}. 
In contrast, a collective measurement strategy allows a joint measurement to be performed on multiple copies. 
This raises a natural question: for a fixed number of copies, can adaptive individual measurement strategies achieve the same minimum average error probability as collective measurement strategies? 
When measurements are unrestricted, adaptive individual measurements can attain the optimal performance of collective measurements for any number of copies of two nonorthogonal pure states \cite{ABB+2005,BLS+2022}. 
However, for certain pairs of noncommuting mixed qubit states, collective measurements can achieve a lower average error probability than any adaptive individual measurement strategy \cite{CDM+2010}. 
Subsequently, researchers experimentally demonstrated this advantage using a superconducting quantum processor \cite{CVM+2023,CEL+2023}. 
For the pair of mixed qubit states with unequal prior probabilities considered in their experiment, a reduction in the discrimination error probability was observed using only two copies. 

For two commuting quantum states and any number of copies, measuring each copy in a common eigenbasis and applying the optimal classical decision rule to the resulting record attains the minimum average error probability achievable by unrestricted collective measurements \cite{H1969,NS2009}. 
Indeed, for any given collective measurement, there always exists a classical post-processing rule that reproduces its outcome distributions under both input states using the complete record obtained from individual measurements \cite{B2012,CDL+2025}. 
However, when measurements are restricted, measurements in the common eigenbasis may no longer be allowed, and the commutativity of the two states is therefore insufficient to guarantee the optimality of individual measurements. 
For example, under the same group-symmetry constraints, certain pairs of commuting states cannot be distinguished by single-copy measurements, whereas collective measurements on two copies can extract information that distinguishes them \cite{HMH2009}. 
Similarly, in tests of maximally entangled states under local operations and classical communication (LOCC) constraints, allowing each party to jointly measure their two local subsystems can reduce the type-II error probability compared with individual measurements while maintaining a zero type-I error probability \cite{HMT2006}.

For certain pairs of quantum states, collective measurements on a finite number of copies can achieve a lower discrimination error probability than the optimal individual measurement strategy. 
A further question is whether collective measurements can also make the error probability decay at a faster exponential rate as the number of copies increases. 
In quantum state discrimination with equal prior probabilities, the optimal average error exponent characterizes the exponential decay rate of the minimum average error probability \cite{ACM+2007,OH2004,FH2026}. 
In asymmetric hypothesis testing, the optimal Stein exponent is the fastest achievable exponential decay rate of the type-II error probability when the type-I error probability is bounded by a fixed constant \cite{HP1991,ON2000}. 
The relationship between these two error exponents and measurement restrictions has been investigated in entanglement resource theory \cite{CWY2023,BP2010,L2025,HY2025,LWZ2026}. 
For the two Werner states supported on the symmetric and antisymmetric subspaces, respectively, researchers showed that repeating the same measurement on each copy attains the optimal average error exponent under LOCC constraints \cite{MW2009}. 
Furthermore, for the same pair of Werner states, with the antisymmetric state taken as the null hypothesis, the locally-measured R\'enyi divergence of any finite positive order grows linearly with the number of copies, and the divergence normalized by the number of copies is exactly equal to the corresponding optimal Stein exponent \cite{RSB2025}.

These results motivate two questions within the resource theory of magic \cite{G1998,BK2005,VMG+2014}. 
When measurements are restricted to classically simulable measurements, under what conditions can collective measurements achieve a strictly lower average discrimination error probability than any adaptive individual measurement strategy for two commuting quantum states with the same number of copies? 
Furthermore, when does this finite-copy advantage translate into a strictly larger error exponent, and how is this advantage reflected in the measured R\'enyi divergences achievable by the two strategies under the same measurement restriction?

In this paper, we consider classically simulable measurements, i.e., measurements for which every measurement effect has a positive discrete Wigner function (PWF) \cite{G2006,PWB2015,HWV+2014}. 
We refer to them as PWF measurements. 
This positive condition is closely related to the classical simulation of quantum circuits. 
When the initial states, quantum operations, and measurements all admit positive phase space representations, the output distributions of the corresponding circuits can be simulated by classical sampling \cite{VFG+2012,ME2012}. 
Previous studies have revealed fundamental limitations of PWF measurements in quantum state and channel discrimination, while also showing that consuming magic resources can improve their discrimination power \cite{ZLZ+2024,WL2026,WL2026+}. 
In particular, Ref. \cite{ZLZ+2024} considered the qutrit Strange state and the maximally mixed state on its orthogonal complement. 
Although these two states are orthogonal, no PWF measurement can distinguish them perfectly with any finite number of copies. 
Under equal prior probabilities, individual PWF measurements already achieve the minimum average error probability attainable by collective PWF measurements. 
Starting from this pair of orthogonal states, we increase the overlap of the second state with the Strange state while keeping their common eigenbasis fixed. 
We then ask when a collective PWF measurement can outperform the optimal adaptive individual strategy on the same number of copies. 
In the asymptotic regime, we further investigate when this advantage leads to a strictly larger error exponent and how it is reflected in the measured R\'enyi divergences associated with these two strategies. 

We study the discrimination of multiple copies of the qutrit Strange state and a commuting state
\begin{equation}
	\sigma_q=q\ket{S}\bra{S}+\frac{1-q}{2}(\mathds{1}-\ket{S}\bra{S}),
\end{equation} 
where $q$ is the weight of $\sigma_q$ on the Strange state. 
We determine the optimal performance of adaptive individual PWF strategies and the optimal trade-off between the type-I and type-II error probabilities for collective PWF measurements on two copies. 
For any $n\geqslant 2$, collective measurements achieve a lower average error probability than the optimal individual strategy on the same $n$ copies under equal prior probabilities if and only if $1/5<q<1$. 
Within this parameter range, a strict advantage can already be obtained by performing a collective measurement on only two copies. 
This advantage persists in the asymptotic regime. 
We prove that the optimal Stein exponent and the optimal average error exponent for collective measurement strategies coincide and attain the unrestricted optimum for $q \geqslant 1/2$. 
We also derive the strong converse exponents for both strategies and show that, for every finite order $\alpha>0$, the regularized measured R\'enyi divergence under collective PWF measurements equals the corresponding optimal Stein exponent.

The remainder of the paper is organized as follows. 
Section II gives the preliminaries of this paper. 
Section III introduces the individual and collective PWF measurement strategies. 
Section IV determines the optimal individual strategy, solves the $2$-copy collective testing problem, and establishes the condition for a collective advantage at arbitrary finite copy numbers. 
Section V derives the optimal error exponents and relates them to the measured R\'enyi divergences. 
Section VI concludes the paper. 

\section{Preliminaries}
\subsection{The discrete Wigner function}
For an odd-prime number $j$, we consider an $n$-qudit Hilbert space $\mathcal{H}=\mathbb{C}^d$ with the dimension $d=j^n$.
Let $\mathbb{Z}_{j} = \{0,1,\cdots,j-1\}$ be the set of congruence classes modulo $j$.
For such systems, $\mathbb{Z}_{j}^{n} \times \mathbb{Z}_{j}^{n}$ plays a role as the corresponding discrete phase space. 
The definitions of the shift operator $X$ and the boost operator $Z$ on the one-qudit Hilbert space $\mathcal{H} = \mathbb{C}^j$ are as follows \cite{S1960}
\begin{equation}
	X \ket{i} = \ket{i+1\mod j}, \quad Z \ket{i} = \omega^i \ket{i}, \quad i \in \mathbb{Z}_{j}, 
\end{equation}
where $\omega = e^{2 \pi i/j}$.
They are called generalized Pauli operators, which generate the discrete Heisenberg-Weyl group (also called the generalized Pauli group \cite{G1997}). 
And they can be expressed in the following forms
\begin{equation}
	X = \sum_{i=0}^{j-1} \ket{i+1} \bra{i}, \quad Z=\sum_{i=0}^{j-1} \omega^i \ket{i} \bra{i}.
\end{equation}
For a point in the discrete phase space $\mathbf{u} = (k,l)$, the corresponding discrete Heisenberg-Weyl operator has the following form 
\begin{equation}
	T_{\mathbf{u}} \coloneqq \tau^{-kl} Z^k X^l,\quad \tau = e^{(j+1)\pi i/j},\quad  k,l \in \mathbb{Z}_{j}.
\end{equation}
The discrete Heisenberg-Weyl operators $T_\mathbf{u}$ can be seen as a set of orthonormal basis of operators on the Hilbert space $\mathcal{H}$, which can generate any operator on the Hilbert space $\mathcal{H}$. 
Now consider a composite system $\mathcal{H}_1 \otimes \cdots \otimes \mathcal{H}_n$ with $\mathrm{dim} \mathcal{H}_1 = j_1, \cdots, \mathrm{dim} \mathcal{H}_{n} = j_n$, the discrete Heisenberg-Weyl operators on the composite system are defined via the tensor products of the discrete Heisenberg-Weyl operators on each subsystem 
\begin{equation}
	T_{\mathbf{u}_1 \oplus \cdots \oplus \mathbf{u}_n} = T_{\mathbf{u}_1}\otimes \cdots \otimes T_{\mathbf{u}_n}.
\end{equation} 
In particular, they generate the discrete Heisenberg-Weyl group
\begin{equation}
	\mathcal{P}_n = \{\tau^a T_{\mathbf{u}}, a \in \mathbb{Z}\}.
\end{equation}

For each point $\mathbf{u}$, the definition of the phase space point operator $A_{\mathbf{u}}$ is as follows \cite{G2007}
\begin{equation}
	A_\mathbf{0} \coloneqq \frac{1}{d}\displaystyle\sum_{\mathbf{u}}T_{\mathbf{u}}, \quad A_{\mathbf{u}} \coloneqq T_{\mathbf{u}}A_{\mathbf{0}}T_{\mathbf{u}}^{\dagger}.
\end{equation}
Some properties of the phase space point operator $A_{\mathbf{u}}$ are as follows:

\begin{enumerate}
	\item $A_{\mathbf{u}}$ is Hermitian;
	\item $\sum_{\mathbf{u}}A_{\mathbf{u}}/d = \mathds{1}$;
	\item $\mathrm{Tr}(A_{\mathbf{u}}A_{\mathbf{u}'}) = d \delta_{\mathbf{u}\mathbf{u}'}$;
	\item $\mathrm{Tr}(A_{\mathbf{u}}) = 1$;
	\item Given a Hermitian operator $H$, $H = \sum_{u}W_H(\mathbf{u})A_{\mathbf{u}}$;
	\item Given $d$-dimensional operators $P$ and $Q$, $\mathrm{Tr}(PQ)=d\sum_{u}W_P(\mathbf{u})W_Q(\mathbf{u})$.
\end{enumerate}

After defining the phase space point operator, the discrete Wigner function of quantum state $\rho$ at the point $\mathbf{u}$ is given by
\begin{equation}
	W_{\rho}(\mathbf{u}) \coloneqq \frac{1}{d}\mathrm{Tr}(A_{\mathbf{u}}\rho).
\end{equation}
More generally, we can replace quantum state $\rho$ with Hermitian operator $\Delta$ in the definition of the discrete Wigner function.

We say a quantum state $\rho$ has PWFs if it satisfies $W_{\rho}(\mathbf{u})\geqslant0, \forall \mathbf{u} \in \mathbb{Z}_{j}^n \times \mathbb{Z}_{j}^n$.
We denote the set of quantum states with PWFs by $\mathcal{W}_+$, i.e.,
\begin{equation}
	\mathcal{W}_+\coloneqq \{\rho:\forall \mathbf{u}, W_\rho(\mathbf{u})\geqslant0, \rho\geqslant 0, \mathrm{Tr}(\rho)=1\}.
\end{equation}

In addition, for an effect $E$ of a positive-operator valued measure (POVM), the corresponding discrete Wigner function is defined as follows
\begin{equation}
	W(E|\mathbf{u}) \coloneqq \mathrm{Tr}(A_{\mathbf{u}}E).
\end{equation}
Similarly, the POVM with $n$ effects $\mathcal{E} = \{E_i\}_{i=1}^{n}$ is a PWF POVM if each effect $E_i$ has PWFs \cite{PWB2015,ZLZ+2024}.
For each effect $E_i$ in POVM $\mathcal{E} = \{E_i\}_{i=1}^{n}$, it has the following quasi-probability distribution of discrete Wigner function over the phase space 
\begin{equation}
	\displaystyle\sum_{i}W(E_i|\mathbf{u}) = 1.
\end{equation}
Refs. \cite{VFG+2012,G2006,WWS2020} pointed out that only negative quasi-probability distribution can accelerate the calculation of quantum computation.
Therefore, we regard PWF POVMs as classically simulable measurements, because they can be effectively simulated on a classical computer, and they cannot realize the computational acceleration in quantum computation \cite{HWV+2014}.

\subsection{Minimum-error quantum state discrimination}
In binary quantum state discrimination, a sender prepares one of two known candidate states according to given prior probabilities, and a receiver uses the measurement outcomes to identify the prepared state. 
In unambiguous discrimination, the receiver may report an inconclusive outcome, but every conclusive decision must be correct \cite{I1987,C1998,RST2003}. 
The goal is to minimize the average probability of an inconclusive outcome subject to this constraint. 
Here we focus on minimum-error discrimination, in which the receiver must decide between the two candidate states in every trial and seeks a measurement strategy that minimizes the average error probability \cite{H1969,H1973}. 
Specifically, let $\rho_0$ and $\rho_1$ denote the candidate states, with prior probabilities $p_0$ and $p_1$, respectively, where $p_0+p_1=1$. 
Given $n$ independent copies of the same unknown state, the input state is either $\rho_0^{\otimes n}$ or $\rho_1^{\otimes n}$. 
Grouping the measurement outcomes according to the final decision yields a two-outcome measurement $\{E,\mathds{1}-E\}$, where $E$ corresponds to identifying $\rho_0^{\otimes n}$ and $\mathds{1}-E$ to identifying $\rho_1^{\otimes n}$. 
The conditional error probabilities are therefore $\mathrm{Tr}[\rho_0^{\otimes n}(\mathds{1}-E)]$ when the input state is $\rho_0^{\otimes n}$ and $\mathrm{Tr}(\rho_1^{\otimes n}E)$ when the input state is $\rho_1^{\otimes n}$.
Weighting these probabilities by their respective prior probabilities gives the average error probability of the strategy,
\begin{equation}
	p_{\mathrm{err}}^{(n)}(E)= p_0\operatorname{Tr}\left[\rho_0^{\otimes n}(\mathds{1}-E)\right]+ p_1\operatorname{Tr}\left(\rho_1^{\otimes n}E\right).
\end{equation}
The minimum average error probability is $p_{\mathrm{err,min}}^{(n)}=\min_E p_{\mathrm{err}}^{(n)}(E)$, where the minimum is taken over all effects $E$ realizable by the allowed measurement strategies.

\section{PWF measurement strategies}

We first introduce the definitions of individual PWF measurement strategies and collective PWF measurement strategies.

\begin{definition}[Individual PWF measurement strategies]
	\label{definition of individual strategy}
	Consider $n$ quantum subsystems, each subsystem associated with a Hilbert space $\mathcal{H}$. 
	An individual PWF measurement strategy applies a single-copy PWF POVM to one subsystem in each of $n$ rounds. 
	Let $z_{<i}=(z_1,\ldots,z_{i-1})$ denote the classical outcomes obtained before round $i$. 
	The choice of PWF POVM in round $i$ may depend on $z_{<i}$.
	For every such history, its effects satisfy
	\begin{equation}
		E_{z_i\mid z_{<i}}\geqslant 0,\qquad\sum_{z_i}E_{z_i\mid z_{<i}}=\mathds{1}, \qquad \mathrm{Tr}\left(A_{\mathbf{u}} E_{z_i\mid z_{<i}}\right)\geqslant 0, \qquad \forall\mathbf{u},z_i.
	\end{equation}
	Only classical information is carried from one round to the next.
	When the subsystems are measured in the order $1,\ldots,n$, the overall PWF effect associated with the complete outcome record
	$\boldsymbol{z}=(z_1,\ldots,z_n)$ is
	\begin{equation}\label{expansion of Mz}
		M_{\boldsymbol{z}} = E_{z_1}\otimes E_{z_2\mid z_1} \otimes\cdots\otimes E_{z_n\mid z_{<n}},
	\end{equation}
	where $E_{z_1}$ denotes the first round PWF effect for the empty history.
	The collection of all $\{M_{\boldsymbol{z}}\}_{\boldsymbol{z}}$ forms the PWF POVM corresponding to the entire individual measurement strategy.
\end{definition}

\begin{definition}[Collective PWF measurement strategies]
	Consider $n$ quantum subsystems, each subsystem associated with a Hilbert space $\mathcal{H}$.
	A collective PWF measurement strategy applies a PWF POVM $\{M_z\}_z$ to the full system $\mathcal H^{\otimes n}$. 
	Its effects satisfy
	\begin{equation}
		M_z\geqslant 0,\qquad \sum_z M_z=\mathds{1}^{\otimes n},\qquad\mathrm{Tr}\left[(A_{\mathbf{u}_1}\otimes\cdots\otimes A_{\mathbf{u}_n})M_z\right]\geqslant 0, \qquad \forall\mathbf{u}_1,\ldots,\mathbf{u}_n,z.
	\end{equation}
	The collection of all $\{M_{z}\}_{z}$ forms the PWF POVM corresponding to the entire collective measurement strategies. 
\end{definition}
In this paper, the pair of states to be discriminated consists of the Strange state and the noisy Strange state, which are defined as 
\begin{equation}\label{definition of strange state}
	\ket{S}=\frac{\ket{1}-\ket{2}}{\sqrt{2}}, \qquad \sigma_q = q\ket{S}\bra{S}+\frac{1-q}{2}(\mathds{1}-\ket{S}\bra{S}),
\end{equation}
where $q\in[0,1]$, $\sigma_q$ is a mixture of the Strange state with probability $q$ and the maximally mixed state on its orthogonal complement with probability $1-q$.
It is easy to see that $\sigma_q$ is orthogonal to the Strange state when $q=0$, $\sigma_q$ is the maximally mixed state when $q=1/3$, and $\sigma_q$ coincides with the Strange state when $q=1$.

According to the definition of phase space point operator in the single qutrit system, it can be obtained that
\begin{equation}\label{expanded equality of A0}
	A_\mathbf{0}=\sum_{i=0}^{2}\ket{i}\bra{-i}=\mathds{1}-2\ket{S}\bra{S},
\end{equation}
where $\mathbf{0}$ denotes the point $(0,0)$, then we have
\begin{gather}
	W_{\ket{S}\bra{S}}(\mathbf{u})=\frac{1}{3}\mathrm{Tr}(A_{\mathbf{u}}\ket{S}\bra{S})=\frac{1}{6}[\mathrm{Tr}(A_{\mathbf{u}})-\mathrm{Tr}(A_{\mathbf{u}}A_{\mathbf{0}})]=\frac{1-3\delta_{\mathbf{u},\mathbf{0}}}{6}=\begin{cases}\displaystyle-\frac{1}{3},&\mathbf{u}=\mathbf{0},\\\displaystyle\frac{1}{6},&\mathbf{u}\ne\mathbf{0}, \end{cases}\label{discrete Wigner function of strange} \\ W_{\sigma_q}(\mathbf{u})=\frac{1}{3}\mathrm{Tr}(A_{\mathbf{u}}\sigma_q)=\frac{3q-1}{6}[\mathrm{Tr}(A_{\mathbf{u}}\ket{S}\bra{S})]+\frac{1-q}{6}=\frac{q+1-9q\delta_{\mathbf{u},\mathbf{0}}+3\delta_{\mathbf{u},\mathbf{0}}}{12}=\begin{cases}\displaystyle\frac{1-2q}{3},&\mathbf{u}=\mathbf{0},\\ \displaystyle\frac{1+q}{12},&\mathbf{u}\ne\mathbf{0} \label{discrete Wigner function of sigma}. \end{cases}
\end{gather}
Therefore, we can get that $\sigma_q$ is a PWF state if and only if $q\leqslant1/2$.

Consider a binary quantum state discrimination task with equal prior probabilities. 
When the states to be discriminated are $(\ket{S}\bra{S})^{\otimes n}$ and $\sigma_q^{\otimes n}$, let $E$ denote the effect corresponding to guessing that the input state is $(\ket{S}\bra{S})^{\otimes n}$, then the average success probability is given by
\begin{equation}
	p_{\mathrm{succ}}^{(n)}(q,E)=\frac{1}{2}\mathrm{Tr}\left[E(\ket{S}\bra{S})^{\otimes n}\right]+\frac{1}{2}\mathrm{Tr}\left[(\mathds{1}-E)\sigma_q^{\otimes n}\right],
\end{equation}
where $n$ is the number of copies of the pair of states to be discriminated.
According to the definition of the individual PWF measurement strategy, we can get that the tensor product POVM associated with any individual PWF measurement strategy constitutes a valid $n$-copy PWF measurement. 
Consequently, for the same number of copies and prior probabilities, the optimal average success probability achievable by collective PWF measurement strategies is no smaller than that achievable by individual PWF measurement strategies, i.e.,
\begin{equation}
	p_{\mathrm{succ,col}}^{(n)}(q) \geqslant p_{\mathrm{succ,ind}}^{(n)}(q).
\end{equation}

In an individual PWF measurement strategy, the single-copy measurement performed in each round may be chosen adaptively based on the classical outcomes obtained in previous rounds. 
For the two states to be discriminated in Eq. \eqref{definition of strange state}, one can perform the same fixed single-copy PWF measurement in every round and apply suitable classical stochastic post-processing to reproduce the outcome distributions of any single-copy PWF measurement for both input states.

\section{Finite-copy advantages of collective PWF measurements}
In this section, we investigate the finite-copy advantage of collective PWF measurements. 
First, we present the following lemma, which establishes that this fixed measurement achieves the optimal average discrimination success probability and that any single-copy PWF measurement can be simulated through classical post-processing of its outcomes.
\begin{lemma}\label{lemma 1}
	For single-copy discrimination of the states defined in Eq. \eqref{definition of strange state} with equal prior probabilities, the following PWF POVM
	\begin{equation}\label{optimal POVM}
		\left\{\frac{\mathds{1}+\ket{S}\bra{S}}{2},\frac{\mathds{1}-\ket{S}\bra{S}}{2}\right\}
	\end{equation}
	achieves the optimal average success probability $(3-q)/4$. 
	Moreover, for every single-copy PWF POVM, a classical post-processing of the outcomes of Eq. \eqref{optimal POVM} reproduces the outcome distributions of that measurement for the given pair of input states.
\end{lemma}

\begin{proof}
	According to Eq. \eqref{expanded equality of A0}, we can get
	\begin{equation}\label{sigmaq}
		\sigma_q=q\ket{S}\bra{S}+\frac{1-q}{2}(\mathds{1}-\ket{S}\bra{S})=\frac{1+q}{2}\ket{S}\bra{S}+\frac{1-q}{2}A_{\mathbf{0}}.
	\end{equation}
	Suppose we have a binary PWF POVM $\{E,\mathds{1}-E\}$, where $E$ is the effect associated with guessing that the input state is the Strange state. 
	Then, for $n=1$, we have
	\begin{equation}
		p_{\mathrm{succ}}^{(1)}(q,E)=\frac{1}{2}\bra{S}E\ket{S}+\frac{1}{2}\left[1-\mathrm{Tr}(\sigma_qE)\right]=\frac{1}{2}+\frac{1-q}{4}\left[\bra{S}E\ket{S}-\mathrm{Tr}(A_{\mathbf{0}}E)\right].
	\end{equation}
	Since $E$ is a PWF effect, we have $\bra{S}E\ket{S}\leqslant1$ and $\mathrm{Tr}(A_{\mathbf{0}}E)\geqslant0$. 
	Thus, by choosing $E=(\mathds{1}+\ket{S}\bra{S})/2$, we can get $\bra{S}E\ket{S}=1$ and $\mathrm{Tr}(A_{\mathbf{0}}E)=0$. 
	Moreover, it can be verified that 
	\begin{equation}
		\mathrm{Tr}(A_{\mathbf{u}}E)=\frac{3-3\delta_{\mathbf{u},\mathbf{0}}}{4}\geqslant0, \qquad \mathrm{Tr}[A_{\mathbf{u}}(\mathds{1}-E)]=\frac{1+3\delta_{\mathbf{u},\mathbf{0}}}{4}\geqslant0.
	\end{equation}
	This proves that the binary POVM $\{E,\mathds{1}-E\}$ is a PWF POVM by choosing $E=(\mathds{1}+\ket{S}\bra{S})/2$. 
	Furthermore, this PWF POVM achieves the optimal average success probability $(3-q)/4$ for single-copy discrimination of the states defined in Eq. \eqref{definition of strange state} with equal prior probabilities.
	
	Fix an arbitrary single-copy PWF POVM $\{F_z\}_z$. 
	If this measurement is performed directly on an input state $\rho$, the probability of obtaining outcome $z$ is given by $\mathrm{Tr}(\rho F_z)$. 
	We now prove that, with suitable classical post-processing, the PWF POVM defined in Eq. \eqref{optimal POVM} can reproduce the outcome distributions of $\{F_z\}_z$ for the pair of input states defined in Eq. \eqref{definition of strange state}.
	We label the two possible outcomes of the POVM in Eq. \eqref{optimal POVM} as $0$ and $1$, respectively. 
	According to the Born rule, we have
	\begin{equation}
		\mathrm{Pr}(0\mid\rho)=\mathrm{Tr}\left(\rho\frac{\mathds{1}+\ket{S}\bra{S}}{2}\right)=\frac{1+\bra{S}\rho\ket{S}}{2}, \qquad \mathrm{Pr}(1\mid\rho)=1-\mathrm{Pr}(0\mid\rho),
	\end{equation}
	where $\mathrm{Pr}(0\mid\rho)$ denotes the probability of obtaining outcome $0$ when the input state is $\rho$.
	Thus, the outcome probabilities for the two input states are summarized in Table \ref{table 1}.  
	\begin{table}[htbp]
		\centering
		\begingroup
		\setlength{\tabcolsep}{12pt}
		\renewcommand{\arraystretch}{1.35}
		\begin{tabular}{c|cc}
			\hline
			Input state & Outcome $0$ & Outcome $1$ \\
			\hline
			$\lvert S\rangle\langle S\rvert$ & $1$ & $0$ \\
			$\sigma_q$ & $(1+q)/2$ & $(1-q)/2$ \\
			\hline
		\end{tabular}\par
		\endgroup
		\caption{Outcome probabilities of the POVM in Eq.~\eqref{optimal POVM} for the two input states.}
		\label{table 1}
	\end{table}
	Next, let $\mathrm{Pr}(z\mid 0)$ denote the conditional probability of randomly outputting the label $z$ after obtaining the measurement outcome $0$. 
	According to the law of total probability, we can get
	\begin{equation}
		\mathrm{Pr}(z\mid \rho)=\mathrm{Pr}(0\mid\rho)\mathrm{Pr}(z\mid 0)+\mathrm{Pr}(1\mid\rho)\mathrm{Pr}(z\mid 1).
	\end{equation}
	When the input state is the Strange state, we have $\mathrm{Pr}(0\mid\rho)=1$ and $\mathrm{Pr}(1\mid\rho)=0$, otherwise, we have $\mathrm{Pr}(0\mid\rho)=(1+q)/2$ and $\mathrm{Pr}(1\mid\rho)=(1-q)/2$. 
	Thus, we have 
	\begin{gather}
		\mathrm{Tr}(\ket{S}\bra{S}F_z)=\mathrm{Pr}(z\mid 0), \\ 	\mathrm{Tr}(\sigma_qF_z)=\frac{1+q}{2}\mathrm{Pr}(z\mid 0)+\frac{1-q}{2}\mathrm{Pr}(z\mid 1).
	\end{gather}
	Combined with Eq. \eqref{sigmaq}, we have $\mathrm{Pr}(z\mid 0)=\mathrm{Tr}(\ket{S}\bra{S}F_z)$ and $\mathrm{Pr}(z\mid 1)=\mathrm{Tr}(A_{\mathbf{0}}F_z)$. 
	Since $F_z$ is a PWF effect, we have
	\begin{equation}
		\mathrm{Pr}(z\mid 0) \geqslant0, \qquad \sum_z\mathrm{Pr}(z\mid 0)=1, \qquad \mathrm{Pr}(z\mid 1) \geqslant0, \qquad \sum_z\mathrm{Pr}(z\mid 1)=1.
	\end{equation}
	Therefore, $\mathrm{Pr}(z\mid\cdot)$ is a classical stochastic map, it reproduces the outcome distributions of the original measurement $\{F_z\}_z$ for both states defined in Eq. \eqref{definition of strange state}.
	This completes the proof.
\end{proof}

We now use Lemma \ref{lemma 1} to determine the optimal average success probability of individual PWF measurements strategies on $n$ copies.

\begin{theorem}\label{theorem 1}
	Let $n\geqslant 1$ and $0\leqslant q\leqslant 1$. 
	For $n$-copy discrimination of the states defined in Eq. \eqref{definition of strange state} with equal prior probabilities, the optimal average success probability over individual PWF measurement strategies is given by
	\begin{equation}\label{optimal individual probability}
		p_{\mathrm{succ,ind}}^{(n)}(q)= 1-\frac{1}{2}\left(\frac{1+q}{2}\right)^n.
	\end{equation}
	One strategy that achieves this optimal value is to perform the POVM given in Eq. \eqref{optimal POVM} on each copy of the states to be discriminated.
\end{theorem}

\begin{proof}
	Consider an arbitrary individual PWF measurement strategy defined in Definition \ref{definition of individual strategy}. 
	In round $i$, after observing the outcomes $z_{<i}=(z_1,\ldots,z_{i-1})$, the strategy measures the $i$-th copy with the POVM $\{E_{z_i\mid z_{<i}}\}_{z_i}$. 
	
	We first show how to reproduce the complete record $(z_1,\ldots,z_n)$ by measuring every copy with the fixed POVM in Eq. \eqref{optimal POVM}.
	Similarly, we label the two possible outcomes of the POVM in Eq. \eqref{optimal POVM} as $0$ and $1$, respectively. 
	Let $b_i\in\{0,1\}$ be the outcome of the fixed POVM on copy $i$.
	Suppose that the first $i-1$ labels $z_1,\ldots,z_{i-1}$ have already been generated. 
	These labels determine which POVM the original strategy would use next. 
	Applying Lemma \ref{lemma 1} to that POVM gives a classical stochastic map $\mathrm{Pr}(z_i\mid b_i,z_{<i})$. 
	After observing $b_i$, we draw the next label $z_i$ according to this map. 
	
	To see that this procedure reproduces the original record, let $\rho$ be either $\ket{S}\bra{S}$ or $\sigma_q$. 
	For the product input state $\rho^{\otimes n}$, measuring the first $i-1$ copies leaves the $i$-th copy in state $\rho$. 
	The probability of obtaining $b_i$ on this copy is therefore $\mathrm{Pr}(b_i\mid\rho)$, independently of the previous labels. 
	According to the law of total probability, the conditional probability of generating $z_i$ after $z_{<i}$ is
	\begin{equation}
		\sum_{b_i=0}^{1}\mathrm{Pr}(b_i\mid\rho)\mathrm{Pr}(z_i\mid b_i,z_{<i})= \mathrm{Tr}\left(\rho E_{z_i\mid z_{<i}}\right),
	\end{equation}
	where the equality follows from Lemma \ref{lemma 1}, and the right-hand side is the probability that the original strategy gives outcome $z_i$ after the same history.
	Moreover, multiplying these conditional probabilities over the $n$ rounds gives the probability of generating the complete record
	$\boldsymbol z=(z_1,\ldots,z_n)$ as 
	\begin{equation}
		\mathrm{Pr}(\boldsymbol z\mid\rho^{\otimes n})= \prod_{i=1}^{n}\mathrm{Tr}\left(\rho E_{z_i\mid z_{<i}}\right)=\mathrm{Tr}\left(\rho^{\otimes n}M_{\boldsymbol z}\right),
	\end{equation}
	where the last equality follows from Eq. \eqref{expansion of Mz}. 
	Therefore, for both states to be discriminated, the measurement records generated by this strategy have the same probability distributions as those generated by the original strategy, implying that the two strategies achieve the same average success probability. 
	
	According to Table \ref{table 1}, any record containing a $1$ has probability $0$ under $(\ket{S}\bra{S})^{\otimes n}$, so we assign every such record to $\sigma_q^{\otimes n}$. 
	The all-zero record occurs with probability $1$ under $(\ket{S}\bra{S})^{\otimes n}$ and with probability $[(1+q)/2]^n$ under $\sigma_q^{\otimes n}$. 
	Since the prior probabilities are equal and $1\geqslant [(1+q)/2]^n$, assigning the all-zero record to $(\ket{S}\bra{S})^{\otimes n}$ is optimal. 
	For $q=1$, either decision for this record is optimal. 
	The only error under the stated rule occurs when the input state is $\sigma_q^{\otimes n}$ and all outcomes are $0$, giving an average error probability of $\frac{1}{2}[(1+q)/2]^n$. 
	Since the fixed measurement can simulate the record of every individual PWF strategy on both input states, no individual strategy achieves a smaller average error probability. 
	Therefore, the optimal average success probability is
	\begin{equation}\label{individual optimal average success probability}
		p_{\mathrm{succ,ind}}^{(n)}(q)= 1-\frac{1}{2}\left(\frac{1+q}{2}\right)^n.
	\end{equation}
	This completes the proof.
\end{proof}
Theorem \ref{theorem 1} shows that, to establish an advantage of collective PWF measurement strategies, their optimal average success probability must exceed the value given in Eq. \eqref{optimal individual probability}. 
We now prove that collective PWF measurements can indeed achieve a strictly higher optimal average success probability in the $2$-copy discrimination setting, i.e. $n=2$. 
To this end, we first define the minimum type-II error probability under PWF measurements. 
\begin{definition}[Minimum type-II error probability under PWF measurements]
	Let $E$ denote the effect corresponding to guessing that the input state is $(\ket{S}\bra{S})^{\otimes n}$. 
	For $0\leqslant s\leqslant 1$, we define the minimum type-II error probability under PWF measurements as follows
	\begin{equation}
		\begin{aligned}
			\beta^{(n)}(q,s) = \min_E\quad & \mathrm{Tr}\left(\sigma_q^{\otimes n} E\right) \\ \mathrm{s.t.}\quad& \mathrm{Tr}\left[(\ket{S}\bra{S})^{\otimes n} E\right] \geqslant s, \\& 0\leqslant E\leqslant\mathds{1}, \\& 0\leqslant\mathrm{Tr}(A_{\mathbf{u}}E)\leqslant 1, \qquad \forall \mathbf{u},
		\end{aligned}
	\end{equation}
	where the constraints on $E$ follow from $\{E, \mathds{1}-E\}$ being a PWF POVM. 
	Here, the type-II error probability is the probability of incorrectly identifying $\sigma_q^{\otimes n}$ as $(\ket{S}\bra{S})^{\otimes n}$. 
	Our goal is to minimize the type-II error probability while fixing the upper bound on the type-I error probability at $1-s$.
\end{definition}
Furthermore, since the measurement considered here acts collectively on $n$ copies, the corresponding strategy is a collective PWF measurement strategy, i.e., $\beta_{\mathrm{col}}^{(n)}(q,s)=\beta^{(n)}(q,s)$. 
When the allowed measurement strategies are restricted to the individual measurement strategies defined in Definition \ref{definition of individual strategy}, we can get $\beta_{\mathrm{ind}}^{(n)}(q,s)$. 

According to Table \ref{table 1}, when the input state is $(\ket{S}\bra{S})^{\otimes n}$, all outcomes are $0$ with certainty. 
Therefore, whenever the measurement outcome $1$ occurs, we can conclude that the input state is $\sigma_q^{\otimes n}$. 
To keep the type-I error probability at most $1-s$, we must accept the $(\ket{S}\bra{S})^{\otimes n}$ hypothesis with probability at least $s$ upon observing the all $0$ outcomes. 
When the input state is $\sigma_q^{\otimes n}$, the outcomes are all $0$ with probability $\left[(1+q)/2\right]^n$. 
Hence the type-II error probability under individual PWF measurement strategies is at least $s\left[(1+q)/2\right]^n$, i.e.,
\begin{equation}\label{type-II error probability}
	\beta_{\mathrm{ind}}^{(n)}(q,s)=s\left(\frac{1+q}{2}\right)^n.
\end{equation}

Eq. \eqref{type-II error probability} gives the minimum type-II error probability achievable by individual PWF measurement strategies under the constraint that the type-I error probability does not exceed $1-s$. 
We now investigate whether collective PWF measurements can further reduce the type-II error probability under the same constraint. 
To this end, we first prove that any PWF measurement effect can be replaced by a PWF measurement effect parameterized by only three real numbers.
\begin{lemma}\label{lemma 2}
	Consider $2$-copy discrimination of the states defined in Eq. \eqref{definition of strange state}. 
	For every $2$-copy PWF measurement $\{E,\mathds{1}-E\}$, there exists a $2$-copy PWF measurement $\{\overline{E},\mathds{1}-\overline{E}\}$ such that
	\begin{equation}
		\mathrm{Tr}(\rho\overline{E})=\mathrm{Tr}(\rho E)
	\end{equation}
	for each of the two input states $\rho$, where $\overline{E}$ has the following form
	\begin{equation}\label{form of overlineE}
		\overline{E}=a(\ket{S}\bra{S})^{\otimes 2}+b\left[\ket{S}\bra{S}\otimes(\mathds{1}-\ket{S}\bra{S})+(\mathds{1}-\ket{S}\bra{S})\otimes\ket{S}\bra{S}\right]+c(\mathds{1}-\ket{S}\bra{S})^{\otimes 2},
	\end{equation}
	where $a,b,c$ are real numbers and $a,b,c\in[0,1]$.
\end{lemma}

\begin{proof}
	According to the property of Clifford invariance \cite{G2006}, for every determinant-one linear transformation $F\in \mathrm{SL}(2,\mathbb{Z}_3)$ on phase space, there exists a Clifford unitary $U_F$ such that
	\begin{equation}\label{Clifford invariance}
		U_F A_{\mathbf{u}} U_F^{\dagger}=A_{F_{\mathbf{u}}}.
	\end{equation}
	We can verify that $U_FA_{\mathbf{0}}U_F^{\dagger}=A_{\mathbf{0}}$, then we have
	\begin{equation}
		U_F\ket{S}\bra{S}U_F^{\dagger}=\ket{S}\bra{S}, \qquad U_F\sigma_qU_F^{\dagger}=\sigma_q.
	\end{equation}
	The first column of $F$ can be any of the eight nonzero vectors in $\mathbb Z_3^2$. 
	Once this column is fixed, the condition $\det F=1$ imposes one nontrivial linear constraint on the two entries of the
	second column and admits exactly three solutions. 
	Thus the group has $8\times 3=24$ elements.
	To obtain an operator invariant under the above Clifford conjugations, we define the following average for any single-copy operator $H$,
	\begin{equation}
		\mathcal{A}(H)
		=\frac{1}{24}\sum_{F\in\mathrm{SL}(2,\mathbb Z_3)}
		U_F H U_F^\dagger,	
	\end{equation}
	where the factor $1/24$ is the reciprocal of the order of the group.
	
	By Eq. \eqref{Clifford invariance}, we have $\mathcal{A}(A_{\mathbf{0}})=A_{\mathbf{0}}$. 
	When $\mathbf{u}\neq \mathbf{0}$, we extend $\mathbf{u}$ to a basis with determinant $1$. 
	Then for any nonzero phase space point $v$, once $F_{\mathbf{u}}=\mathbf{v}$ is specified, there are exactly three possible choices for the image of the second basis vector, each of which uniquely determines a transformation $F$.
	Therefore, we can get
	\begin{equation}
		\mathcal{A}(A_{\mathbf{u}})=\frac{3}{24}\sum_{\mathbf{v}\neq \mathbf{0}}A_{\mathbf{v}}=\frac{3\mathds{1}-A_{\mathbf{0}}}{8}, \qquad \mathbf{u}\neq \mathbf{0},
	\end{equation}
	where the last equality follows from $\sum_{\mathbf{v}} A_{\mathbf{v}}=3\mathds{1}$.
	Since the phase point operators form a basis for the single-copy
	operator space, $\mathcal{A}(H)$ is a linear combination of $\mathds{1}$ and $A_{\mathbf{0}}$. 
	Using Eq. \eqref{expanded equality of A0}, we have
	\begin{equation}\label{expansion of AH}
		\mathcal A(H)=x\ket{S}\bra{S}+y(\mathds{1}-\ket{S}\bra{S}).
	\end{equation}
	To determine $x$ and $y$, multiply both sides of Eq. \eqref{expansion of AH} by the projections $\ket{S}\bra{S}$ and $\mathds{1}-\ket{S}\bra{S}$, respectively, and then take the trace.
	We have
	\begin{equation}
		\mathrm{Tr}(\ket{S}\bra{S}\mathcal{A}(H))=\frac{1}{24}\sum_{F}\mathrm{Tr}(\ket{S}\bra{S}U_FHU_F^{\dagger})=\frac{1}{24}\sum_{F}\mathrm{Tr}(U_F^{\dagger}\ket{S}\bra{S}U_FH)=\mathrm{Tr}(\ket{S}\bra{S}H).
	\end{equation}
	Then it can be obtained that
	\begin{equation}
		x=\mathrm{Tr}\left(\ket{S}\bra{S}H\right), \qquad 2y=\mathrm{Tr}\left[(\mathds{1}-\ket{S}\bra{S})H\right].
	\end{equation}
	
	Next, we consider a $2$-copy system and write $E'=(\mathcal{A}\otimes\mathcal{A})(E)$. 
	Since every $2$-copy operator is a linear combination of product
	operators, $E'$ has the following form
	\begin{equation}
		E'=a(\ket{S}\bra{S})^{\otimes 2}+b_1\left[\ket{S}\bra{S}\otimes(\mathds{1}-\ket{S}\bra{S})\right]+b_2\left[(\mathds{1}-\ket{S}\bra{S})\otimes\ket{S}\bra{S}\right]+c(\mathds{1}-\ket{S}\bra{S})^{\otimes 2}.
	\end{equation}
	Both states to be discriminated are also invariant under the exchange of the two copies. 
	Therefore, we further average $E'$ with the effect obtained by swapping the two copies, i.e., $\overline{E}=1/2\left(E'+\mathrm{SWAP}\,E'\,\mathrm{SWAP}^{\dagger}\right)$.
	The $\mathrm{SWAP}$ operation leaves the first and fourth terms of $E'$ invariant and interchanges the two middle terms. 
	Thus both middle terms acquire the same coefficient $b=(b_1+b_2)/2$.
	For either state $\rho$ to be discriminated, since the state on each copy is invariant under the corresponding Clifford conjugation, we have
	\begin{equation}
		(U_F\otimes U_G)^{\dagger}\rho(U_F\otimes U_G)=\rho,
	\end{equation}
	where $U_F,U_G$ are Clifford unitaries. 
	By the cyclicity of the trace, we have $\mathrm{Tr}(\rho\overline{E})=\mathrm{Tr}(\rho E)$.
	Moreover, unitary conjugation and averaging preserve the bounds $0\leqslant E\leqslant \mathds{1}$, so $0\leqslant\overline{E}\leqslant \mathds{1}$. 
	Moreover, the Clifford conjugations and the SWAP gate permute the $2$-copy phase points. 
	Each phase point value of $\overline E$ is therefore an average of phase point values of $E$ and also lies in $[0,1]$. 
	Then, it follows that $\{\overline{E},\mathds{1}-\overline{E}\}$ is a PWF measurement if $\{E,\mathds{1}-E\}$ is a PWF measurement.
	This completes the proof. 
\end{proof}

By Lemma \ref{lemma 2}, when discriminating between $(\ket{S}\bra{S})^{\otimes 2}$ and $\sigma_q^{\otimes 2}$, it suffices to consider the measurement effect $\overline{E}$ characterized by three real parameters $a,b,c$. 
We now present the following lemma, which characterizes the admissible ranges of $a,b,c$ for which $\{\overline{E},\mathds{1}-\overline{E}\}$ constitutes a valid PWF POVM. 

\begin{lemma}
	Let $\overline{E}$ have the specified form defined in Eq. \eqref{form of overlineE} with $a,b,c\in[0,1]$. 
	Then $\{\overline{E},\mathds{1}-\overline{E}\}$ is a $2$-copy PWF measurement if and only if
	\begin{equation}\label{value range}
		0 \leqslant a-4b+4c \leqslant 1, \qquad 0 \leqslant \frac{-a+b+2c}{2} \leqslant 1, \qquad 0 \leqslant \frac{a+2b+c}{4} \leqslant 1.
	\end{equation}
\end{lemma}

\begin{proof}
	We first compute the phase point values of the two single-copy
	projections $\ket{S}\bra{S}$ and $\mathds{1}-\ket{S}\bra{S}$. 
	We can get
	\begin{equation}
		\mathrm{Tr}(A_{\mathbf{u}}\ket{S}\bra{S})=\frac{1-3\delta_{\mathbf{u},\mathbf{0}}}{2}, \qquad \mathrm{Tr}\left[A_{\mathbf{u}}(\mathds{1}-\ket{S}\bra{S})\right]=\frac{1+3\delta_{\mathbf{u},\mathbf{0}}}{2}.
	\end{equation}
	For any single-copy operators $X$ and $Y$, we have $\mathrm{Tr}\left[(A_{\mathbf{u}}\otimes A_{\mathbf{v}})(X\otimes Y)\right]=\mathrm{Tr}(A_{\mathbf{u}}X)\mathrm{Tr}(A_{\mathbf{v}}Y)$.
	Thus, we have
	\begin{equation}
		\mathrm{Tr}\left[(A_{\mathbf{u}}\otimes A_{\mathbf{v}})\overline{E}\right]
		=
		\begin{cases}
			a\cdot(-1)^2+b\cdot[(-1)\cdot 2+2\cdot(-1)]+c\cdot2^2=a-4b+4c,& \mathbf{u}=\mathbf{v}=\mathbf{0}, \\[6pt] a\cdot(-1)\cdot\displaystyle\frac{1}{2}+b\cdot[(-1)\cdot\displaystyle \frac{1}{2}+2\cdot\displaystyle\frac{1}{2}]+c\cdot2\cdot\frac{1}{2}=\displaystyle\frac{-a+b+2c}{2}, & \mathbf{u}=\mathbf{0},\mathbf{v}\neq\mathbf{u} \quad \text{or} \quad \mathbf{v}=\mathbf{0},\mathbf{u}\neq\mathbf{v}, \\[6pt] a\cdot\displaystyle\frac{1}{4}+b\cdot(\displaystyle\frac{1}{4}+\displaystyle\frac{1}{4})+c\cdot\displaystyle\frac{1}{4}=\displaystyle\frac{a+2b+c}{4}, & \mathbf{u}\neq\mathbf{0}\quad \text{and}\quad\mathbf{v}\neq\mathbf{0}.
		\end{cases}
	\end{equation}
	Moreover, we have
	\begin{equation}
		\mathrm{Tr}\left[(A_{\mathbf{u}}\otimes A_{\mathbf{v}})\overline{E}\right]+\mathrm{Tr}\left[(A_{\mathbf{u}}\otimes A_{\mathbf{v}})(\mathds{1}-\overline{E})\right]=\mathrm{Tr}(A_{\mathbf{u}}\otimes A_{\mathbf{v}})=\mathrm{Tr}(A_{\mathbf{u}})\mathrm{Tr}(A_{\mathbf{v}})=1.
	\end{equation}
	At each $2$-copy phase space point, the sum of the phase point values of $\overline{E}$ and $\mathds{1}-\overline{E}$ is equal to $1$.
	Therefore, the $\{\overline{E},\mathds{1}-\overline{E}\}$ is a PWF measurement if and only if Eq. \eqref{value range} holds. 
	This completes the proof.
\end{proof}

We now determine the minimum $2$-copy type-II error probability achievable by collective PWF measurement strategies and compare it with the $2$-copy optimal value achieved by individual PWF measurement strategies, as given in Eq. \eqref{type-II error probability}. 
This comparison allows us to determine whether collective measurement strategies can reduce the type-II error probability. 
We now give the following theorem. 

\begin{theorem}\label{theorem 2}
	Let $1/5\leqslant q\leqslant1$ and $0\leqslant s\leqslant1$. 
	Consider $2$-copy discrimination of the states defined in Eq. \eqref{definition of strange state} with a type-I error probability at most $1-s$, the minimum type-II error probability over collective PWF measurement strategies is given by
	\begin{equation}\label{type-II error probability over collective PWF measurement strategy}
		\beta_{\mathrm{col}}^{(2)}(q,s)=
		\begin{cases}
			\displaystyle s\left[q^2+\frac{(1-q)^2}{2}\right], &0\leqslant s\leqslant \displaystyle\frac{1}{3},\\ \displaystyle s\left(\frac{1+q}{2}\right)^2-\frac{(1-q)(5q-1)}{12}, &\displaystyle\frac{1}{3}\leqslant s\leqslant 1.
		\end{cases}
	\end{equation}
	Moreover, for $1/5<q<1$ and $s>0$, this error probability is strictly smaller than the error probability over individual PWF measurement strategies on the same input states. 
\end{theorem}

\begin{proof}
	According to Lemma \ref{lemma 2}, it suffices to consider the PWF measurement $\{\overline{E},\mathds{1}-\overline{E}\}$ characterized by the parameters $a,b,c$, which can reproduce the discrimination outcomes of any PWF measurement. 
	When the input state is $(\ket{S}\bra{S})^{\otimes 2}$, the probability of correctly identifying it as the Strange state is $\mathrm{Tr}\left[(\ket{S}\bra{S})^{\otimes 2}\overline{E}\right]=a$. 
	Therefore, requiring the type-I error probability to be at most $1-s$ is equivalent to imposing the constraint $a\geqslant s$. 
	Moreover, we can get the type-II error probability as follows
	\begin{equation}\label{2-copy type-II error probability}
		\mathrm{Tr}(\sigma_q^{\otimes 2}\overline{E})=q^2a+2q(1-q)b+(1-q)^2c.
	\end{equation}
	By Eq. \eqref{value range}, we can obtain $c\geqslant (a-b)/2$. 
	Substituting this lower bound into $a-4b+4c\leqslant 1$ yields $3a-6b\leqslant 1$. 
	Combining this with $a\geqslant s$ and $b\geqslant 0$, we have
	\begin{equation}
		b\geqslant \max\left\{0,\frac{3s-1}{6}\right\}.
	\end{equation}
	Then substituting the lower bound of $c$ into Eq. \eqref{2-copy type-II error probability}, we can get
	\begin{equation}\label{lower bound of 2-copy type-II error probability}
		\mathrm{Tr}(\sigma_q^{\otimes2}\overline{E})\geqslant \left[q^2+\frac{(1-q)^2}{2}\right]a+\frac{(1-q)(5q-1)}{2}b.
	\end{equation}
	When $1/5\leqslant q\leqslant 1$, both coefficients on the right-hand side of the above inequality are non-negative. 
	Next, if $0\leqslant s\leqslant 1/3$, we have $b\geqslant 0$, whereas for $1/3\leqslant s\leqslant 1$, we have $b\geqslant (3s-1)/6$. 
	Combined with $a\geqslant s$, substituting these lower bounds of $a$ and $b$ into Eq. \eqref{lower bound of 2-copy type-II error probability} yields Eq. \eqref{type-II error probability over collective PWF measurement strategy}. 
	Moreover, this lower bound is achievable by choosing
	\begin{equation}\label{optimal value of abc}
		a=s, \qquad b=\max\left\{0,\frac{3s-1}{6}\right\}, \qquad c=\frac{s-b}{2}. 
	\end{equation} 
	Since $0\leqslant b\leqslant s\leqslant 1$, all the above coefficients lie in $[0,1]$. 
	In this case, we have $a-4b+4c=\min\{3s,1\}$ and $(-a+b+2c)/2=0$. 
	Furthermore, since $(a+2b+c)/4$ is a convex combination of $a,b,c$, we can verify that Eq. \eqref{value range} holds. 
	Therefore, the above choice of coefficients yields a PWF measurement. 
	
	Combined with Eq. \eqref{type-II error probability} and Eq. \eqref{type-II error probability over collective PWF measurement strategy}, we have 
	\begin{equation}
		\beta_{\mathrm{ind}}^{(2)}(q,s)-\beta_{\mathrm{col}}^{(2)}(q,s)=
		\begin{cases}
			\displaystyle \frac{s(1-q)(5q-1)}{4}, & 0\leqslant s\leqslant \displaystyle\frac{1}{3}, \\[6pt] \displaystyle \frac{(1-q)(5q-1)}{12}, & \displaystyle\frac{1}{3}\leqslant s\leqslant 1.
		\end{cases}
	\end{equation}
	For $1/5<q<1$ and $s>0$, the above expression is strictly positive. 
	This demonstrates that collective PWF measurement strategies achieve a strictly smaller type-II error probability than individual PWF measurement strategies. 
	This completes the proof.
\end{proof}

Theorem \ref{theorem 2} establishes the minimum $2$-copy type-II error probability achievable by collective PWF measurement strategies, subject to the constraint that the type-I error probability does not exceed $1-s$. 
We now derive the following corollaries, which give the optimal average discrimination success probability when the two input states have equal prior probabilities of $1/2$.

\begin{corollary}\label{corollary 1}
	Consider $2$-copy discrimination of the states defined in Eq. \eqref{definition of strange state} with equal prior probabilities of $1/2$.  
	For $0\leqslant q\leqslant 1/5$, the optimal average success probabilities over collective and individual PWF measurement strategies are given by
	\begin{equation}
		p_{\mathrm{succ,col}}^{(2)}(q)=p_{\mathrm{succ,ind}}^{(2)}(q)=1-\frac{(1+q)^2}{8}.
	\end{equation}
\end{corollary}

\begin{proof}
	According to Theorem \ref{theorem 1}, for $2$-copy discrimination of the states defined in Eq. \eqref{definition of strange state} with equal prior probabilities, the optimal average success probability over individual PWF measurement strategies is given by
	\begin{equation}
		p_{\mathrm{succ,ind}}^{(2)}(q)=1-\frac{(1+q)^2}{8}.
	\end{equation}
	We now prove that, for $0\leqslant q\leqslant 1/5$, even when a collective PWF measurement strategy is used, the optimal average success probability remains equal to $1-(1+q)^2/8$. 
	
	Consider an arbitrary $2$-copy PWF measurement, and let $E$ denote the measurement effect corresponding to identifying the input state as $(\ket{S}\bra{S})^{\otimes 2}$. 
	According to Lemma \ref{lemma 2}, $E$ can be replaced by a three-parameter effect $\overline{E}$ without changing the measurement outcome for either input state. 
	When the input state is $(\ket{S}\bra{S})^{\otimes 2}$, the probability of correctly identifying it is $a$. 
	When the input state is $\sigma_q^{\otimes 2}$, the probability of incorrectly identifying it as $(\ket{S}\bra{S})^{\otimes 2}$ is given by 
	\begin{equation}
		\mathrm{Tr}(\sigma_q^{\otimes 2}\overline{E})=q^2a+2q(1-q)b+(1-q)^2c.
	\end{equation}
	Next, according to Eq. \eqref{value range}, we have 
	\begin{equation}
		(a-4b+4c)+4(-a+b+2c)=-3a+12c\geqslant 0.
	\end{equation}
	Thus, we can get $b\geqslant a-2c$ and $c\geqslant a/4$. 
	Then, it can be obtained that
	\begin{equation}\label{lower bound of error probability}
		\begin{aligned}
			\mathrm{Tr}(\sigma_q^{\otimes 2}\overline{E})&\geqslant q^2a+2q(1-q)(a-2c)+(1-q)^2c \\&=(2q-q^2)a+(1-q)(1-5q)c \\&\geqslant\left[2q-q^2+\frac{(1-q)(1-5q)}{4}\right]a \\&=\left(\frac{1+q}{2}\right)^2a,
		\end{aligned}
	\end{equation}
	where the first inequality follows from $b\geqslant a-2c$, the second inequality follows from $c\geqslant a/4$. 
	Meanwhile, when the input state is $(\ket{S}\bra{S})^{\otimes 2}$, the probability of correctly identifying it is $a$, when the input state is $\sigma_q^{\otimes 2}$, the probability of correctly identifying it is $1-\mathrm{Tr}(\sigma_q^{\otimes 2}\overline{E})$. 
	Therefore, the optimal average success probability of this measurement satisfies
	\begin{equation}
		\begin{aligned}
			p_{\mathrm{succ,col}}^{(2)}(q,\overline{E})&=\frac{1}{2}a+\frac{1}{2}\left[1-\mathrm{Tr}(\sigma_q^{\otimes 2}\overline{E})\right] \\ &\leqslant\frac{1}{2}+\frac{a}{2}\left[1-\left(\frac{1+q}{2}\right)^2\right] \\ &\leqslant \frac{1}{2}+\frac{1}{2}\left[1-\left(\frac{1+q}{2}\right)^2\right] \\ &=1-\frac{(1+q)^2}{8},
		\end{aligned}
	\end{equation}
	where the first inequality follows from Eq. \eqref{lower bound of error probability}, the second inequality follows from $0\leqslant a\leqslant 1$ and $0\leqslant q\leqslant 1$. 
	This upper bound holds for every $2$-copy collective PWF measurement.
	By Theorem \ref{theorem 1}, an individual PWF measurement strategy attains the same value. 
	Thus, we have
	\begin{equation}
		p_{\mathrm{succ,col}}^{(2)}(q)=p_{\mathrm{succ,ind}}^{(2)}(q)=1-\frac{(1+q)^2}{8}.
	\end{equation}
	This completes the proof. 
\end{proof}

Corollary \ref{corollary 1} shows that, for $0\leqslant q\leqslant 1/5$ and $n=2$, collective and individual PWF measurement strategies achieve the same optimal average success probability. 
We now consider the case $1/5\leqslant q\leqslant 1$.

\begin{corollary}\label{corollary 2}
	Consider $2$-copy discrimination of the states defined in Eq. \eqref{definition of strange state} with equal prior probabilities of $1/2$.  
	For $1/5\leqslant q\leqslant 1$, the optimal average success probability over collective PWF measurement strategies is given by
	\begin{equation}\label{success probability of 2-ind}
		p_{\mathrm{succ,col}}^{(2)}(q)=\frac{5-2q^2}{6}.
	\end{equation}
\end{corollary}

\begin{proof}
	Fix the probability of correctly identifying $(\ket{S}\bra{S})^{\otimes 2}$ at $s$.
	The optimal effect constructed in Theorem \ref{theorem 2} attains $\beta_{\mathrm{col}}^{(2)}(q,s)$ with correct identification probability $s$. 
	Thus, for this fixed $s$, the largest average success probability under equal prior probabilities is
	\begin{equation}
		\frac{1+s-\beta_{\mathrm{col}}^{(2)}(q,s)}{2}=
		\begin{cases}
			\displaystyle\frac{1}{2}+\frac{s(1-q)(1+3q)}4,& 0\leqslant s\leqslant \frac13, \\[6pt]\displaystyle\frac{1}{2}+\frac{s(1-q)(3+q)}8+\frac{(1-q)(5q-1)}{24},& \frac{1}{3}\leqslant s\leqslant 1.
		\end{cases}
	\end{equation}
	The two expressions coincide at $s=1/3$. 
	Their slopes are $(1-q)(1+3q)/4$ and $(1-q)(3+q)/8$, respectively, both of which are nonnegative for $1/5\leqslant q\leqslant 1$. 
	Hence the maximum is attained at $s=1$, and
	\begin{equation}\label{optimal average success probability}
		p_{\mathrm{succ,col}}^{(2)}(q)=\max_{0\leqslant s\leqslant 1}\frac{1+s-\beta_{\mathrm{col}}^{(2)}(q,s)}{2}=\frac{2-\beta_{\mathrm{col}}^{(2)}(q,1)}{2}.
	\end{equation}
	When we set $s=1$, according to Eq. \eqref{optimal value of abc}, we have
	\begin{equation}
		a=1, \qquad b=\frac{1}{3}, \qquad c=\frac{1}{3}.
	\end{equation}
	By Lemma \ref{lemma 2}, the corresponding optimal discrimination effect has eigenvalue $a=1$ on the subspace spanned by $\ket{S}^{\otimes 2}$, while its eigenvalues on the remaining three orthogonal subspaces are $b=1/3$, $b=1/3$, and $c=1/3$, respectively. 
	Therefore, this measurement effect can be used to construct a PWF measurement. 
	Moreover, the projections onto these three subspaces sum to $\mathds{1}-(\ket{S}\bra{S})^{\otimes 2}$. 
	Hence the optimal effect is
	\begin{equation}\label{optimal effect}
		\overline{E}=(\ket{S}\bra{S})^{\otimes 2} +\frac{1}{3}\left[\mathds{1}-(\ket{S}\bra{S})^{\otimes 2}\right]=\frac{\mathds{1}+2(\ket{S}\bra{S})^{\otimes 2}}{3}.
	\end{equation}
	
	For the PWF measurement $\{\overline{E},\mathds{1}-\overline{E}\}$, we identify the outcome associated with $\overline{E}$ as $(\ket{S}\bra{S})^{\otimes 2}$. 
	When the input state is $(\ket{S}\bra{S})^{\otimes 2}$, this outcome occurs with probability $1$, so the type-I error probability is $0$. 
	When the input state is $\sigma_q^{\otimes 2}$, we can get
	\begin{equation}
		\mathrm{Tr}\left(\sigma_q^{\otimes 2}\overline{E}\right)=q^2+\frac{1-q^2}{3}=\frac{1+2q^2}{3}.
	\end{equation}
	Overall, we have
	\begin{equation}
		p_{\mathrm{succ,col}}^{(2)}(q)=p_{\mathrm{succ,col}}^{(2)}(q,\overline{E})=1-\frac{1}{2}\left(0+\frac{1+2q^2}{3}\right)=\frac{5-2q^2}{6}.
	\end{equation}
	This completes the proof. 
\end{proof}

Corollary \ref{corollary 2} gives the optimal average success probability for a collective PWF measurement strategy when the two input states are $(\ket{S}\bra{S})^{\otimes 2}$ and $\sigma_q^{\otimes 2}$ with $1/5\leqslant q\leqslant 1$.
To determine whether collective measurement strategies can achieve a higher discrimination success probability than individual measurement strategies, we compare the result of Corollary \ref{corollary 2} with that of Theorem \ref{theorem 1} for $n=2$.
According to Eq. \eqref{optimal individual probability}, the optimal individual strategy succeeds with probability $p_{\mathrm{succ,ind}}^{(2)}(q)=1-(1+q)^2/8$. 
Subtracting the individual optimum success probability from the collective optimum success probability gives
\begin{equation}\label{difference of strategy}
	p_{\mathrm{succ,col}}^{(2)}(q)-p_{\mathrm{succ,ind}}^{(2)}(q)=\frac{5-2q^2}{6}-\left(1-\frac{(1+q)^2}{8}\right)=\frac{(1-q)(5q-1)}{24}.
\end{equation}
When $1/5<q<1$, it is easy to verify that Eq. \eqref{difference of strategy} is strictly positive.
Therefore, the collective PWF measurement strategy achieves a greater discrimination advantage than the individual PWF measurement strategy in this interval.

According to the definition of $\sigma_q$, $\ket{S}$ is an eigenstate of $\sigma_q$ with eigenvalue $q$. 
Therefore, we have $\mathrm{Tr}\left[(\ket{S}\bra{S})^{\otimes 2}\sigma_q^{\otimes 2}\right]=\mathrm{Tr}\left(\ket{S}\bra{S}\sigma_q\right)\mathrm{Tr}\left(\ket{S}\bra{S}\sigma_q\right)=q^2$.
Consequently, the probability of obtaining an outcome in the subspace orthogonal to $\ket{S}^{\otimes 2}$ is $1-q^2$. 
In contrast, when the input state is $(\ket{S}\bra{S})^{\otimes 2}$, the probabilities of obtaining these two outcomes are $1$ and $0$, respectively.
Since both input states are block diagonal with respect to these two orthogonal subspaces, we can perform a projective measurement onto $(\ket{S}\bra{S})^{\otimes 2}$ and its orthogonal complement, followed by the optimal decision for each outcome. 
If the outcome corresponds to the orthogonal complement, the input state must be $\sigma_q^{\otimes 2}$. 
If the outcome corresponds to the $\ket{S}^{\otimes 2}$ direction, its probabilities under $(\ket{S}\bra{S})^{\otimes 2}$ and $\sigma_q^{\otimes 2}$ are $1$ and $q^2$, respectively. 
An error therefore occurs only when the actual input state is $\sigma_q^{\otimes 2}$ and the measurement outcome corresponds to the $\ket{S}^{\otimes 2}$ direction. 
Hence, the average error probability is $q^2/2$, and the corresponding optimal average success probability under unrestricted measurement strategies is given by
\begin{equation}\label{unrestricted measurement strategy}
	p_{\mathrm{succ}}^{(2)}(q)=1-\frac{q^2}{2}.
\end{equation}

\begin{figure}[H]
	\centering
	\includegraphics[width=0.6\linewidth]{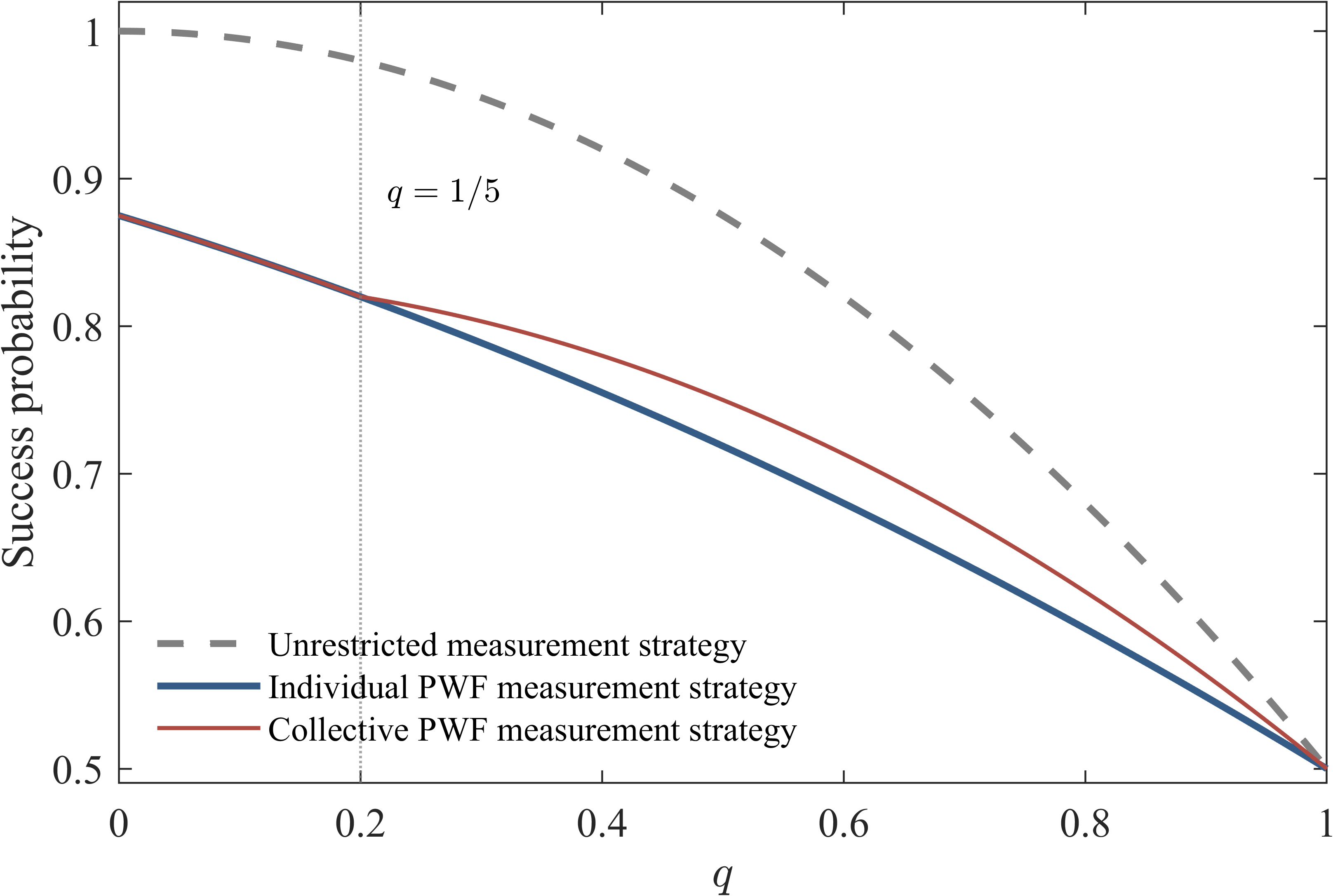}
	\caption{Optimal average success probability for discriminating $(\ket{S}\bra{S})^{\otimes 2}$ from $\sigma_q^{\otimes 2}$ with equal priors $1/2$. The blue and red curves correspond to the success probabilities of individual and collective PWF measurement strategies, respectively. The dashed gray curve correspond to the success probability of unrestricted measurement strategies. The vertical dotted line marks $q=1/5$.}
	\label{figure 1}
\end{figure}

Figure \ref{figure 1} shows the optimal average success probabilities of the unrestricted measurement strategy, the individual PWF measurement strategy, and the collective PWF measurement strategy as functions of $q$. 
According to Corollary \ref{corollary 1}, when $0\leqslant q\leqslant 1/5$, the individual and collective PWF measurement strategies achieve the same optimal average success probability, and therefore the two curves coincide. 
When $1/5<q<1$, the curve for the collective PWF measurement strategy lies above that for the individual PWF measurement strategy, and their difference is given by Eq. \eqref{difference of strategy}, which indicates that the collective measurement strategy provides a greater discrimination advantage. 
The gray dashed curve in the figure represents the optimal average success probability using unrestricted measurement strategies, as given by Eq. \eqref{unrestricted measurement strategy}. 
When $q=1$, the two input states coincide, and all three curves intersect at the same point. 

\section{Exact Error Exponents and Measured Rényi Divergences}
In the previous section, we compared the optimal average discrimination success probabilities achievable by individual and collective PWF measurement strategies for the same $2$-copy input states. 
We proved that, when the two input states are $(\ket{S}\bra{S})^{\otimes 2}$ and $\sigma_q^{\otimes 2}$ with equal prior probabilities of $1/2$, the collective PWF measurement strategy achieves a strictly higher average success probability than the individual PWF measurement strategy if and only if $1/5<q<1$. 
In this section, we extend the analysis to $n\geqslant 2$ copies and investigate whether the parameter range of $q$ in which collective PWF measurements provide an advantage changes with the number of copies. 
We further determine the asymptotic exponential decay rates of both the optimal average error probability and the minimum type-II error probability under a prescribed constraint on the type-I error probability as $n\to\infty$.

To this end, we first establish a lower bound on the error probability that applies to arbitrary numbers of copies and arbitrary collective PWF measurement strategies. 
Let $E$ denote the measurement effect corresponding to identifying the input state as $(\ket{S}\bra{S})^{\otimes n}$. 
When the input state is $(\ket{S}\bra{S})^{\otimes n}$, the probability $\mathrm{Tr}\left[(\ket{S}\bra{S})^{\otimes n}E\right]$ is the probability of correctly identifying the Strange state. 
In contrast, when the input state is $\sigma_q^{\otimes n}$, the probability $\mathrm{Tr}(\sigma_q^{\otimes n}E)$ is the type-II error probability. 
The following lemma establishes an inequality relating these two probabilities, thereby providing a lower bound on the type-II error probability when the probability of correctly identifying the Strange state is required to be at least $s$. 

\begin{lemma}\label{lemma 4}
	Consider $n$-copy discrimination of the states defined in Eq. \eqref{definition of strange state} and an arbitrary $n$-copy collective PWF measurement $\{E,\mathds{1}-E\}$, where $E$ denotes the measurement effect corresponding to identifying the input state as $(\ket{S}\bra{S})^{\otimes n}$. 
	For $n\geqslant 1$ and $0\leqslant q\leqslant 1$, we have
	\begin{equation}
		\mathrm{Tr}(\sigma_q^{\otimes n}E)\geqslant r(q)^n \mathrm{Tr}\left[(\ket{S}\bra{S})^{\otimes n}E\right],
	\end{equation}
	where $r(q)=
	\begin{cases}
		\displaystyle \frac{1+q}{2}, & 0\leqslant q\leqslant \dfrac{1}{5},\\[6pt] \displaystyle \frac{2-q}{3}, & \dfrac{1}{5}\leqslant q\leqslant \dfrac{1}{2},\\[6pt] q,  & \dfrac{1}{2}\leqslant q\leqslant 1.
	\end{cases}$
\end{lemma}

\begin{proof}
	First, for any Hermitian operator $H$, we have
	\begin{equation}
		\mathrm{Tr}(HE)=\sum_{\mathbf{u}}W_H(\mathbf{u})\mathrm{Tr}(A_{\mathbf{u}}E),
	\end{equation}
	where $E$ is the PWF effect, and we use the properties of the phase space point operators $A_{\mathbf{u}}$. 
	We now consider three cases according to the value of $q$. 
	
	(i)~When $0\leqslant q\leqslant 1/5$, according to Eqs. \eqref{discrete Wigner function of strange} and \eqref{discrete Wigner function of sigma}, we have
	\begin{equation}
		W_{\sigma_q}(\mathbf{u})=\frac{1+q}{2}|W_{\ket{S}\bra{S}}(\mathbf{u})|, \qquad \forall \mathbf{u}\neq\mathbf{0}.
	\end{equation}
	For $\mathbf{u}=\mathbf{0}$, we can get
	\begin{equation}
		W_{\sigma_q}(\mathbf{0})-\frac{1+q}{2}|W_{\ket{S}\bra{S}}(\mathbf{0})|=\frac{1-2q}{3}-\frac{1+q}{6}=\frac{1-5q}{6}\geqslant 0.
	\end{equation}
	Therefore, we have
	\begin{equation}
		W_{\sigma_q}(\mathbf{u})\geqslant \frac{1+q}{2}|W_{\ket{S}\bra{S}}(\mathbf{u})|, \qquad \forall \mathbf{u}.
	\end{equation}
	Using the multiplicativity of the Wigner function under tensor products, we obtain
	\begin{equation}
		W_{\sigma_q^{\otimes n}}(\mathbf{u})\geqslant \left(\frac{1+q}{2}\right)^nW_{(\ket{S}\bra{S})^{\otimes n}}(\mathbf{u}), \qquad \forall \mathbf{u}.
	\end{equation}
	Multiplying both sides by $\mathrm{Tr}(A_{\mathbf{u}}E)$ and summing over all phase space points yields the result for the first parameter range.
	
	(ii)~When $1/5 \leqslant q\leqslant 1/2$, we introduce an auxiliary operator $\widetilde{\sigma}_q$ defined as
	\begin{equation}
		\widetilde{\sigma}_q =\sigma_q-\frac{2(1-2q)}{3}A_{\mathbf{0}}.
	\end{equation}
	Since $W_{A_{\mathbf{0}}}(\mathbf{u})=\delta_{\mathbf{u},\mathbf{0}}$, we have
	\begin{equation}
		W_{\widetilde{\sigma}_q}(\mathbf{u})=\frac{1}{3}\mathrm{Tr}\left[A_{\mathbf{u}}\left(\sigma_q-\frac{2(1-2q)}{3}A_{\mathbf{0}}\right)\right]=W_{\sigma_q}(\mathbf{u})-\frac{2(1-2q)}{3}\delta_{\mathbf{u},\mathbf{0}}=
		\begin{cases}
			-W_{\sigma_q}(\mathbf{u}),&\mathbf{u}=\mathbf{0},\\ W_{\sigma_q}(\mathbf{u}),&\mathbf{u}\neq \mathbf{0},
		\end{cases}
	\end{equation}
	Next, consider an arbitrary $n$-copy phase space point $\mathbf{u}=(\mathbf{u}_1,\ldots,\mathbf{u}_n)$, and let $l$ denote the number of indices $i$ for which $\mathbf{u}_i=\mathbf{0}$. 
	According to the definition of $\widetilde{\sigma}_q$, when $l$ is even, we have $W_{\widetilde{\sigma}_q^{\otimes n}}(\mathbf{u})=W_{\sigma_q^{\otimes n}}(\mathbf{u})$. 
	Moreover, when $l$ is odd, we have $W_{\widetilde{\sigma}_q^{\otimes n}}(\mathbf{u})=-W_{\sigma_q^{\otimes n}}(\mathbf{u})$. 
	In both cases, we obtain
	\begin{equation}
		W_{\sigma_q^{\otimes n}}(\mathbf{u})\geqslant W_{\widetilde{\sigma}_q^{\otimes n}}(\mathbf{u}).
	\end{equation}
	Multiplying both sides by $\mathrm{Tr}(A_{\mathbf{u}}E)$ and summing over all phase space points, we can get
	\begin{equation}\label{trace inequality}
		\mathrm{Tr}(\sigma_q^{\otimes n}E)\geqslant \mathrm{Tr}(\widetilde{\sigma}_q^{\otimes n}E).
	\end{equation}
	Furthermore, according to Eq. \eqref{expanded equality of A0}, we have 
	\begin{equation}
		\widetilde{\sigma}_q=\frac{2-q}{3}\ket{S}\bra{S}+\frac{5q-1}{6}(\mathds{1}-\ket{S}\bra{S}).
	\end{equation}
	Since $q\geqslant 1/5$, we can get
	\begin{equation}\label{widetilde sigma inequality}
		\widetilde{\sigma}_q^{\otimes n}\geqslant \left(\frac{2-q}{3}\right)^n(\ket{S}\bra{S})^{\otimes n}. 
	\end{equation}
	Combining Eq. \eqref{trace inequality} and Eq. \eqref{widetilde sigma inequality}, we have
	\begin{equation}
		\mathrm{Tr}(\sigma_q^{\otimes n}E)\geqslant \left(\frac{2-q}{3}\right)^n\mathrm{Tr}\left[(\ket{S}\bra{S})^{\otimes n}E\right].
	\end{equation} 
	This yields the result for the second parameter range. 
	
	(iii)~When $1/2\leqslant q\leqslant 1$, according to the definition of $\sigma_q$, we have
	\begin{equation}
		\sigma_q^{\otimes n}\geqslant q^n(\ket{S}\bra{S})^{\otimes n}
	\end{equation}
	Multiplying both sides by $E$ and taking the trace yields the result for the third parameter range. 
	This completes the proof.
\end{proof}

Lemma \ref{lemma 4} establishes a lower bound on the type-II error probability of any collective PWF measurement strategy, under the constraint that the probability of correctly identifying $(\ket{S}\bra{S})^{\otimes n}$ is at least $s$. 
We now compare this bound with the optimal average discrimination success probability achievable by individual PWF measurement strategies, as established in Theorem \ref{theorem 1}. 

\begin{theorem}\label{theorem 3}
	Consider $n$-copy discrimination of the states defined in Eq. \eqref{definition of strange state} and an arbitrary $n$-copy collective PWF measurement $\{E,\mathds{1}-E\}$, where $E$ denotes the measurement effect corresponding to identifying the input state as $(\ket{S}\bra{S})^{\otimes n}$. 
	Let $s$ denote the minimum probability of correctly identifying $(\ket{S}\bra{S})^{\otimes n}$. 
	Then, for $q\in[0,1/5]\cup\{1\}$, $n\geqslant 1$, and $0\leqslant s\leqslant 1$, we have 
	\begin{equation}
		\beta_{\mathrm{col}}^{(n)}(q,s)=\beta_{\mathrm{ind}}^{(n)}(q,s).
	\end{equation}
	Furthermore, for $n\geqslant 2$ and $0<s\leqslant 1$, we can get
	\begin{equation}
		\beta_{\mathrm{col}}^{(n)}(q,s)<\beta_{\mathrm{ind}}^{(n)}(q,s)
	\end{equation}
	if and only if $1/5<q<1$.
\end{theorem}

\begin{proof}
	(i)~When $0\leqslant q\leqslant 1/5$, according to Lemma \ref{lemma 4}, we have
	\begin{equation}\label{0<q<1/5}
		\mathrm{Tr}(\sigma_q^{\otimes n}E)\geqslant \left(\frac{1+q}{2}\right)^n \mathrm{Tr}\left[(\ket{S}\bra{S})^{\otimes n}E\right]
	\end{equation}
	If the probability of correctly identifying $(\ket{S}\bra{S})^{\otimes n}$ is required to be at least $s$, then the right-hand side of Eq. \eqref{0<q<1/5} is bounded by $s((1+q)/2)^n$. 
	Therefore, by optimizing over all collective PWF measurement strategies, we have
	\begin{equation}
		\beta_{\mathrm{col}}^{(n)}(q,s)\geqslant s\left(\frac{1+q}{2}\right)^n.
	\end{equation}
	
	We now show that this lower bound can be achieved by an individual PWF measurement strategy. 
	First, we apply an individual PWF measurement strategy to each copy of the state to be discriminated. 
	Since both input states are product states, it follows from Table \ref{table 1} that probability of obtaining $0$ in all $n$ measurement outcomes is given by $1$ when the input state is $(\ket{S}\bra{S})^{\otimes n}$, and the probability is $[(1+q)/2]^n$ when the input state is $\sigma_q^{\otimes n}$. 
	Next, when all $n$ measurement outcomes are $0$, we identify the input state as $(\ket{S}\bra{S})^{\otimes n}$ with probability $s$. 
	In this way, the probability of correctly identifying $(\ket{S}\bra{S})^{\otimes n}$ is $s$. 
	By Eq. \eqref{type-II error probability}, the corresponding type-II error probability is $s((1+q)/2)^n$. 
	Therefore, we can get
	\begin{equation}
		s\left(\frac{1+q}{2}\right)^n\leqslant \beta_{\mathrm{col}}^{(n)}(q,s) \leqslant \beta_{\mathrm{ind}}^{(n)}(q,s) \leqslant s\left(\frac{1+q}{2}\right)^n,
	\end{equation}
	where the second inequality follows from every individual PWF measurement strategy is also an admissible $n$-copy collective PWF measurement strategy, the third inequality follows from the minimum type-II error probability over all individual PWF measurement strategies is no greater than the error probability achieved by this particular individual strategy.
	
	(ii)~When $1/5<q<1$ and $n\geqslant 2$, recall the optimal $2$-copy PWF effect $\overline{E}=[\mathds{1}+2(\ket{S}\bra{S})^{\otimes 2}]/3$ constructed in Eq. \eqref{optimal effect}. 
	Next, we construct an $n$-copy PWF measurement whose type-II error probability is strictly smaller than the optimal value achievable by individual PWF measurement strategies, as given in Eq. \eqref{type-II error probability}. 
	To this end, we perform the $2$-copy measurement $\{\overline{E},\mathds{1}-\overline{E}\}$ on the first two copies of the states to be discriminated, and independently perform the single-copy measurement defined in Eq. \eqref{optimal POVM} on each of the remaining $n-2$ copies. 
	We identify the input state as $(\ket{S}\bra{S})^{\otimes n}$ only when all measurements yield outcomes corresponding to $\ket{S}\bra{S}$. 
	Then the corresponding $n$-copy measurement effect is given by
	\begin{equation}
		E_n=\overline{E}\otimes \left(\frac{\mathds{1}+\ket{S}\bra{S}}{2}\right)^{\otimes (n-2)}.
	\end{equation}
	For $n=2$, we can take $E_2=\overline{E}$. 
	Since the measurements performed on each part are all PWF measurements, $\{E_n,\mathds{1}-E_n\}$ constitutes an $n$-copy PWF measurement. 
	Furthermore, $E_n$ identifies $(\ket{S}\bra{S})^{\otimes n}$ with probability $1$, we have
	\begin{equation}
		\mathrm{Tr}\left[(\ket{S}\bra{S})^{\otimes n}E_n\right]=1.
	\end{equation}
	When the input state is $\sigma_q^{\otimes n}$, since $\mathrm{Tr}(\sigma_q^{\otimes 2}\overline{E})=(1+2q^2)/3$, and the probability of obtaining outcome $0$ on each of the remaining copies is $(1+q)/2$, we obtain
	\begin{equation}
		\mathrm{Tr}(\sigma_q^{\otimes n}E_n)=\frac{1+2q^2}{3}\left(\frac{1+q}{2}\right)^{n-2}.
	\end{equation}
	We now compare the type-II error probabilities of individual and collective PWF measurement strategies, i.e., the probabilities of incorrectly identifying $\sigma_q^{\otimes n}$ as $(\ket{S}\bra{S})^{\otimes n}$. 
	Since both strategies correctly identify $(\ket{S}\bra{S})^{\otimes n}$ with probability $1$, i.e., $s=1$, determining which strategy performs better reduces to comparing their probabilities of incorrectly identifying $\sigma_q^{\otimes n}$ as $(\ket{S}\bra{S})^{\otimes n}$. 
	Moreover, these strategies both require that all measurement outcomes on the remaining $n-2$ copies be $0$ for the final decision to be $(\ket{S}\bra{S})^{\otimes n}$. 
	Therefore, we have
	\begin{equation}
		\begin{aligned}
			\beta_{\mathrm{ind}}^{(n)}(q,1)-\beta_{\mathrm{col}}^{(n)}(q,1)&\geqslant \beta_{\mathrm{ind}}^{(n)}(q,1)-\mathrm{Tr}\left(\sigma_q^{\otimes n}E_n\right) \\&=\left[\left(\frac{1+q}{2}\right)^2-\frac{1+2q^2}{3}\right]\left(\frac{1+q}{2}\right)^{n-2} \\&=\frac{(1-q)(5q-1)}{12}\left(\frac{1+q}{2}\right)^{n-2} \\&>0,
		\end{aligned}
	\end{equation}
	where the strict inequality follows from $1/5<q<1$. 
	
	Furthermore, for any $0<s<1$, we still perform the collective PWF measurement $\{E_n,\mathds{1}-E_n\}$ constructed above. 
	If the outcome corresponding to $E_n$ is obtained, we identify the input state as $(\ket{S}\bra{S})^{\otimes n}$ with probability $s$, and as $\sigma_q^{\otimes n}$ with probability $1-s$. 
	If the outcome corresponding to $\mathds{1}-E_n$ is obtained, we identify the input state as $\sigma_q^{\otimes n}$. 
	At this time, the measurement effect corresponding to identifying the input state as $(\ket{S}\bra{S})^{\otimes n}$ is $sE_n$.
	Since the original measurement correctly identifies $(\ket{S}\bra{S})^{\otimes n}$ with probability $1$, the modified strategy has a correct identification probability $s$, and its corresponding type-II error probability is $s\mathrm{Tr}(\sigma_q^{\otimes n}E_n)$. 
	Moreover, we have
	\begin{equation}
		\beta_{\mathrm{ind}}^{(n)}(q,s)=s\left(\frac{1+q}{2}\right)^n=s\beta_{\mathrm{ind}}^{(n)}(q,1).
	\end{equation}  
	Therefore, for $n\geqslant 2$ and $1/5<q<1$, we can get
	\begin{equation}
		\beta_{\mathrm{col}}^{(n)}(q,s)\leqslant s\mathrm{Tr}\left(\sigma_q^{\otimes n}E_n\right)<s\beta_{\mathrm{ind}}^{(n)}(q,1)=\beta_{\mathrm{ind}}^{(n)}(q,s).
	\end{equation}
	
	(iii)~When $q=1$, the two input states coincide. 
	Therefore, the probability of identifying either input state as $(\ket{S}\bra{S})^{\otimes n}$ is the same, and we have
	\begin{equation}
		\beta_{\mathrm{col}}^{(n)}(q,s)=\beta_{\mathrm{ind}}^{(n)}(q,s)=s.
	\end{equation}
	This completes the proof.
\end{proof}

Notably, when $q=0$, the minimum average error probability given by Theorem \ref{theorem 3} is $2^{-(n+1)}$, which coincides with the result proved in Ref. \cite{ZLZ+2024}.
We now present the following corollary, which characterizes the optimal average success probabilities achievable by different discrimination strategies when the two input states occur with equal prior probabilities.

\begin{corollary}
	Consider $n$-copy discrimination of the states defined in Eq. \eqref{definition of strange state} with equal prior probabilities of $1/2$.  
	For $n\geqslant 2$ and $0<s\leqslant 1$, we have
	\begin{equation}
		p_{\mathrm{succ,col}}^{(n)}(q)>p_{\mathrm{succ,ind}}^{(n)}(q)
	\end{equation}
	if and only if $1/5<q<1$. 
\end{corollary}

\begin{proof}
	When the two input states occur with equal prior probabilities, the parameter ranges identified in Theorem \ref{theorem 3} also characterize the advantage of collective PWF measurement strategies in terms of the average success probability. 
	
	For $1/5<q<1$, Theorem \ref{theorem 1} shows that the optimal individual PWF measurement strategy correctly identifies $(\ket{S}\bra{S})^{\otimes n}$ with probability $1$. 
	By setting $s=1$ in Theorem \ref{theorem 3}, we find that collective PWF measurements can strictly reduce the type-II error probability while maintaining type-I error probability as $0$, thereby achieving a higher average success probability.
	
	For $0\leqslant q\leqslant 1/5$, Theorem \ref{theorem 3} shows that the minimum type-II error probabilities achievable by the two classes of strategies coincide for every correct identification probability of $s$. 
	Consequently, optimizing over $s$ yields the same optimal average success probability for both strategies. 
	
	For $q=1$, the two input states coincide, and both strategies achieve the same average success probability of $1/2$. 
	Therefore, for any $n\geqslant 2$, we have
	\begin{equation}
		p_{\mathrm{succ,col}}^{(n)}(q)>p_{\mathrm{succ,ind}}^{(n)}(q)
	\end{equation}
	if and only if $1/5<q<1$. 
	This completes the proof. 
\end{proof}

Theorem \ref{theorem 3} shows that, for $1/5<q<1$, performing a collective PWF measurement on only the first two copies of the $n$-copy states to be discriminated, while applying individual PWF measurements to the remaining copies, is sufficient to achieve a strictly smaller average error probability than the optimal individual PWF measurement strategy. 
However, in this construction, the ratio of the average error probabilities of the two strategies is independent of the number of copies $n$, implying that they have the same error exponent. 
To determine the optimal error exponent achievable by collective PWF measurement strategies, we construct a family of collective PWF measurements acting jointly on $n$ copies and establish their asymptotic optimality using the previously derived lower bound on the error probability. 

\begin{lemma}\label{lemma 5}
	Consider $n$-copy discrimination of the states defined in Eq. \eqref{definition of strange state}. 
	For every $n\geqslant 1$, define
	\begin{equation}\label{widetilde E}
		\widetilde{E}=(\ket{S}\bra{S})^{\otimes n}+\left(\frac{2\mathds{1}-\ket{S}\bra{S}}{3}\right)^{\otimes n}-\left(\frac{2\ket{S}\bra{S}-\mathds{1}}{3}\right)^{\otimes n}.
	\end{equation}
	Then $\{\widetilde{E},\mathds{1}-\widetilde{E}\}$ is an $n$-copy PWF measurement. 
	Let $\widetilde{E}$ denote the measurement effect corresponding to identifying the input state as $(\ket{S}\bra{S})^{\otimes n}$. 
	For every $0\leqslant q,s\leqslant 1$, the type-I error probability is $0$, and the type-II error probability is given by
	\begin{equation}
		\mathrm{Tr}\left(\sigma_q^{\otimes n}\widetilde{E}\right)=q^n+\left(\frac{2-q}{3}\right)^n-\left(\frac{2q-1}{3}\right)^n.
	\end{equation}
\end{lemma}

\begin{proof}
	We first show that $0\leqslant\widetilde{E}\leqslant \mathds{1}$. 
	Each single-copy operator in Eq. \eqref{widetilde E} is diagonal with respect to the decomposition into the subspace spanned by $\ket{S}$ and its orthogonal complement. 
	The eigenvalues of the three single-copy operators are summarized in Table \ref{table 2}.  
	\begin{table}[htbp]
		\centering
		\begingroup
		\setlength{\tabcolsep}{12pt}
		\renewcommand{\arraystretch}{1.35}
		\begin{tabular}{c|ccc}
			\hline & $\ket{S}\bra{S}$ & $(2\mathds{1}-\ket{S}\bra{S})/3$ & $(2\ket{S}\bra{S}-\mathds{1})/3$ \\ \hline $\mathrm{span}\{\ket{S}\}$       & 1 & 1/3 &  1/3 \\ $\mathrm{span}\{\ket{S}\}^{\perp}$ & 0 & 2/3 & -1/3 \\ \hline
		\end{tabular}\par
		\endgroup
		\caption{The eigenvalues of the three single-copy operators.}
		\label{table 2}
	\end{table}
	
	From Table \ref{table 2}, we can get the eigenvalue of $\widetilde{E}$ is $1+(1/3)^n-(1/3)^n=1$ on $\ket{S}^{\otimes n}$. 
	Now consider a tensor product subspace with $k$ factors in the orthogonal complement, where $1\leqslant k\leqslant n$. 
	The eigenvalue of the first term in Eq. \eqref{widetilde E} vanishes on this subspace, and the eigenvalues of the second and third terms are given by
	\begin{equation}
		\left(\frac{2}{3}\right)^k\left(\frac{1}{3}\right)^{n-k}=\frac{2^k}{3^n}, \qquad\left(-\frac{1}{3}\right)^k\left(\frac{1}{3}\right)^{n-k}=\frac{(-1)^k}{3^n}.
	\end{equation}
	Hence the eigenvalue of $\widetilde{E}$ on this subspace is $\left[2^k-(-1)^k\right]/3^n$.
	Since $0\leqslant 2^k-(-1)^k\leqslant 2^n+1\leqslant 3^n$, this eigenvalue lies in $[0,1]$. 
	These subspaces, together with the subspace spanned by $\ket{S}^{\otimes n}$, exhaust the $n$-copy space. 
	Thus, we have $0\leqslant\widetilde{E}\leqslant \mathds{1}$.
	
	We next verify $\{\widetilde{E},\mathds{1}-\widetilde{E}\}$ is an $n$-copy PWF measurement. 
	Using Eqs. \eqref{discrete Wigner function of strange} and \eqref{expanded equality of A0}, we obtain
	\begin{equation} 
		\mathrm{Tr}\left[A_{\mathbf{u}}\left(\frac{2\mathds{1}-\ket{S}\bra{S}}{3}\right)\right]=\begin{cases}1,&\mathbf{u}=\mathbf{0},\\\dfrac{1}{2},&\mathbf{u}\neq\mathbf{0}, \end{cases}\qquad \mathrm{Tr}\left[A_{\mathbf{u}}\left(\frac{2\ket{S}\bra{S}-\mathds{1}}{3}\right)\right]=\begin{cases}-1,&\mathbf{u}=\mathbf{0},\\ 0,&\mathbf{u}\neq\mathbf{0}. \end{cases}
	\end{equation}
	Next, consider an arbitrary $n$-copy phase space point $\mathbf{u}=(\mathbf{u}_1,\ldots,\mathbf{u}_n)$, and let $l$ denote the number of indices $i$ for which $\mathbf{u}_i=\mathbf{0}$.
	If $l=n$, the phase point value of $\widetilde{E}$ is $(-1)^n+1-(-1)^n=1$. 
	When $l<n$, at least one component corresponds to a nonzero phase space point, so the phase point value of the third tensor product term vanishes. 
	Adding the first two terms, we have
	\begin{equation}
		\mathrm{Tr}(A_{\mathbf{u}}\widetilde{E})=\frac{(-1)^l}{2^{n-l}}+\frac{1}{2^{n-l}}=\frac{1+(-1)^l}{2^{n-l}}.
	\end{equation}
	This value is zero for odd $l$ and equals $2/2^{n-l}\leqslant 1$ for even $l$, since $n-l\geqslant 1$. 
	Hence every phase point value of $\widetilde{E}$ lies in $[0,1]$. 
	The complementary effect has phase point values $1-\mathrm{Tr}(A_{\mathbf{u}}\widetilde{E})\geqslant 0$.
	It follows that $\{\widetilde{E},\mathds{1}-\widetilde{E}\}$ is a PWF measurement.
	
	Moreover, it remains to compute the two error probabilities. 
	The eigenvalue of $\widetilde{E}$ on $\ket{S}^{\otimes n}$ is $1$, so the measurement correctly identifies $(\ket{S}\bra{S})^{\otimes n}$ with probability $1$. 
	Thus the type-I error probability is $0$. 
	For the other input state $\sigma_q^{\otimes n}$, the definition of $\sigma_q$ gives $\mathrm{Tr}(\sigma_q\ket{S}\bra{S})=q$. 
	Consequently, we can get
	\begin{equation}
		\mathrm{Tr}\left[\sigma_q\left(\frac{2\mathds{1}-\ket{S}\bra{S}}{3}\right)\right]=\frac{2-q}{3}, \qquad\mathrm{Tr}\left[\sigma_q\left(\frac{2\ket{S}\bra{S}-\mathds{1}}{3}\right)\right]=\frac{2q-1}{3}.
	\end{equation}
	Since $\mathrm{Tr}(\sigma_q^{\otimes n}X^{\otimes n})=[\mathrm{Tr}(\sigma_qX)]^n$, we have
	\begin{equation}
		\mathrm{Tr}\left(\sigma_q^{\otimes n}\widetilde{E}\right)=q^n+\left(\frac{2-q}{3}\right)^n-\left(\frac{2q-1}{3}\right)^n.
	\end{equation}
	This completes the proof. 
\end{proof}

Theorem \ref{theorem 3} identifies the parameter range in which collective PWF measurement strategies outperform individual PWF measurement strategies for a finite number of copies. 
We further investigate the exponential rate at which the minimum error probability achievable by collective PWF measurement strategies decreases as the number of copies $n$ increases. 
The following theorem characterizes both the optimal average error exponent under equal prior probabilities and the optimal Stein exponent under a constraint on the type-I error probability. 

\begin{theorem}\label{theorem 4}
	Consider $n$-copy discrimination of the states defined in Eq. \eqref{definition of strange state}. 
	Let $0\leqslant q\leqslant 1$, set $s=1-\varepsilon$, and fix a type-I error bound $0\leqslant\varepsilon<1$, the limits defining both the optimal average error exponent and the optimal Stein exponent for collective PWF measurement strategies exist and satisfy
	\begin{equation}
		\lim_{n\to\infty}-\frac{1}{n}\log_2\left[1-p_{\mathrm{succ,col}}^{(n)}(q)\right]=\lim_{n\to\infty}-\frac{1}{n}\log_2\beta_{\mathrm{col}}^{(n)}(q,s)=\xi(q),
	\end{equation}
	where $\xi(q)=-\log_2 r(q)=
	\begin{cases}
		\displaystyle \log_2\frac{2}{1+q},& 0\leqslant q\leqslant 1/5,\\[5pt]\displaystyle \log_2\frac{3}{2-q},& 1/5\leqslant q\leqslant 1/2,\\[5pt]\displaystyle -\log_2 q,& 1/2\leqslant q\leqslant 1,
	\end{cases}$ $r(q)$ is given in Lemma \ref{lemma 4}. 
\end{theorem}

\begin{proof}
	To establish upper bounds on the minimum type-II error probability and the minimum average error probability under equal prior probabilities, we first choose a PWF measurement that correctly identifies $(\ket{S}\bra{S})^{\otimes n}$ with probability $1$. 
	This measurement satisfies the upper bound $\varepsilon\geqslant 0$ on the type-I error probability. 
	Therefore, it suffices to estimate the probability of incorrectly identifying $\sigma_q^{\otimes n}$ as $(\ket{S}\bra{S})^{\otimes n}$ under this measurement. 
	For $0\leqslant q\leqslant 1/5$, according to Theorem \ref{theorem 3}, we have 
	\begin{equation}
		\beta_{\mathrm{col}}^{(n)}(q,1)=\beta_{\mathrm{ind}}^{(n)}(q,1)=\left(\frac{1+q}{2}\right)^n=r(q)^n.
	\end{equation}
	For $1/5\leqslant q\leqslant 1$, we choose the collective PWF measurement $\{\widetilde{E},\mathds{1}-\widetilde{E}\}$ defined in Lemma \ref{lemma 5}. 
	This measurement correctly identifies $(\ket{S}\bra{S})^{\otimes n}$ with probability $1$. 
	In this range of $q$, we have
	\begin{equation}
		r(q)=\max\left\{q,\frac{2-q}{3}\right\}, \qquad \left|\frac{2q-1}{3}\right|\leqslant\frac{1}{3}\leqslant r(q).
	\end{equation}
	Moreover, according to Lemma \ref{lemma 5}, we can get
	\begin{equation}
		\beta_{\mathrm{col}}^{(n)}(q,1)\leqslant\mathrm{Tr}(\sigma_q^{\otimes n}\widetilde{E})=q^n+\left(\frac{2-q}{3}\right)^n-\left(\frac{2q-1}{3}\right)^n\leqslant q^n+\left(\frac{2-q}{3}\right)^n+\left|\frac{2q-1}{3}\right|^n\leqslant 3r(q)^n.
	\end{equation}
	Thus, for every $q\in[0,1]$, there exists an admissible collective PWF measurement strategy with type-I error probability $0$ and type-II error probability at most $3r(q)^n$. 
	
	We now determine the Stein exponent, let $s=1-\varepsilon>0$.
	We apply the following classical post-processing to the measurement chosen above. 
	If the original decision is $(\ket{S}\bra{S})^{\otimes n}$, we retain this decision with probability $s$ and change it to $\sigma_q^{\otimes n}$ with probability $1-s$. 
	If the original decision is $\sigma_q^{\otimes n}$, we retain it. 
	In this way, the probability of correctly identifying $(\ket{S}\bra{S})^{\otimes n}$ decreases from $1$ to $s$, so the type-I error probability is $\varepsilon$. 
	Meanwhile, the probability of incorrectly identifying $\sigma_q^{\otimes n}$ as $(\ket{S}\bra{S})^{\otimes n}$ is also multiplied by $s$. 
	Consequently, we have
	\begin{equation}
		\beta_{\mathrm{col}}^{(n)}(q,s)\leqslant 3sr(q)^n.
	\end{equation}
	Conversely, Lemma \ref{lemma 4} gives a type-II error probability of at least $sr(q)^n$ for every collective PWF measurement strategy that correctly identifies $(\ket{S}\bra{S})^{\otimes n}$ with probability at least $s$. 
	Combining the two bounds gives
	\begin{equation}
		sr(q)^n\leqslant\beta_{\mathrm{col}}^{(n)}(q,s)\leqslant 3sr(q)^n.
	\end{equation}
	Taking negative base-two logarithms and dividing by $n$ yields
	\begin{equation}
		-\log_2 r(q)-\frac{\log_2(3s)}{n}\leqslant -\frac{1}{n}\log_2\beta_{\mathrm{col}}^{(n)}(q,s)\leqslant -\log_2 r(q)-\frac{\log_2 s}{n}.
	\end{equation}
	Since $s=1-\varepsilon$ is fixed, taking the limit as $n\to\infty$ shows that both sides of the inequality converge to $-\log_2 r(q)$. 
	This gives the optimal Stein exponent.
	
	Next, consider the optimal average error exponent with equal prior probabilities. 
	Let $\{E,\mathds{1}-E\}$ be an arbitrary collective PWF measurement, where $E$ corresponds to identifying $(\ket{S}\bra{S})^{\otimes n}$. 
	Let $a=\mathrm{Tr}\left[(\ket{S}\bra{S})^{\otimes n}E\right]$ denote the probability of correctly identifying $(\ket{S}\bra{S})^{\otimes n}$ under this measurement.
	Then the type-I error probability is $1-a$, and Lemma \ref{lemma 4} gives the type-II error probability of $\mathrm{Tr}(\sigma_q^{\otimes n}E)\geqslant ar(q)^n$. 
	Since the input states occur with equal prior probabilities, the average error probability satisfies
	\begin{equation}
		\frac{1-a+\mathrm{Tr}(\sigma_q^{\otimes n}E)}{2}\geqslant \frac{1-a+ar(q)^n}{2}=\frac{r(q)^n+(1-a)[1-r(q)^n]}{2}\geqslant \frac{1}{2}r(q)^n,
	\end{equation}
	where the last inequality follows from $a\leqslant 1$ and $r(q)\leqslant 1$. 
	This lower bound holds for every collective PWF measurement strategy.
	On the other hand, the measurement chosen at the beginning of the proof has type-I error probability $0$, and its average error probability is at most $3r(q)^n/2$. 
	Therefore, we conclude that
	\begin{equation}
		\frac{1}{2} r(q)^n\leqslant 1-p_{\mathrm{succ,col}}^{(n)}(q)\leqslant \frac{3}{2} r(q)^n.
	\end{equation}
	Taking negative base-two logarithms, dividing by $n$, and letting $n\to\infty$ gives the optimal average error exponent $-\log_2 r(q)$. 
	This completes the proof. 
\end{proof}

Theorem \ref{theorem 4} determines the optimal Stein exponent for collective PWF measurements when the probability of correctly identifying $(\ket{S}\bra{S})^{\otimes n}$ is bounded below by a fixed $s>0$.
We now prescribe a decay rate $R$ for the type-II error probability and ask how large the probability of correctly identifying $(\ket{S}\bra{S})^{\otimes n}$ can be under this constraint. 
When $R$ exceeds the optimal Stein exponent of the measurement strategy, this probability tends to $0$. 
For unrestricted quantum measurements, the optimal decay rate in this regime is characterized by the sandwiched R\'enyi divergences \cite{MO2015}. 
The following corollary gives its exact decay exponent for both individual and collective PWF measurements. 

\begin{corollary}
	Let $q\in[0,1]$ and $R\geqslant 0$. 
	For $\mathrm{x}\in\{\mathrm{ind},\mathrm{col}\}$, let $S_{\mathrm{x}}^{(n)}(q,R)$ denote the maximum probability of correctly identifying $(\ket{S}\bra{S})^{\otimes n}$ over PWF measurement strategies of class $\mathrm{x}$ with type-II error probability at most $2^{-nR}$. 
	Then we have
	\begin{equation}
		\lim_{n\to\infty}-\frac{1}{n}\log_2 S_{\mathrm{x}}^{(n)}(q,R)=\max\{0,R-\xi_{\mathrm{x}}(q)\},
	\end{equation}
	where
	\begin{equation}
		\xi_{\mathrm{ind}}(q)=\log_2\frac{2}{1+q}, \qquad \xi_{\mathrm{col}}(q)=\xi(q)=-\log_2 r(q).
	\end{equation}
\end{corollary}

\begin{proof}
	Fix $n$, $q$, and $R$. 
	By definition, $\beta_{\mathrm{x}}^{(n)}(q,s)$ is the minimum type-II error probability among strategies of class $\mathrm{x}$ that correctly identify $(\ket{S}\bra{S})^{\otimes n}$ with probability at least $s$. 
	If $\beta_{\mathrm{x}}^{(n)}(q,s)\leqslant 2^{-nR}$, a strategy attaining this minimum meets the type-II error bound and has correct identification probability at least $s$. 
	Conversely, if a strategy satisfies both requirements, the minimum type-II error probability over all strategies with correct identification probability at least $s$ is also at most $2^{-nR}$. 
	Thus, $S_{\mathrm{x}}^{(n)}(q,R)$ is the largest $s\in[0,1]$ satisfying
	\begin{equation}
		\beta_{\mathrm{x}}^{(n)}(q,s)\leqslant 2^{-nR}.
	\end{equation}
	
	First, we consider individual PWF measurement strategies. 
	According to Eq. \eqref{type-II error probability}, we have $\beta_{\mathrm{ind}}^{(n)}(q,s)=s[(1+q)/2]^n$. 
	Since $\xi_{\mathrm{ind}}(q)=\log_2[2/(1+q)]$, we have $2^{-\xi_{\mathrm{ind}}(q)}=(1+q)/2$. 
	Hence the type-II error constraint is equivalent to
	\begin{equation}
		s2^{-n\xi_{\mathrm{ind}}(q)}\leqslant 2^{-nR}.
	\end{equation}
	Dividing both sides by $2^{-n\xi_{\mathrm{ind}}(q)}$ gives
	\begin{equation}
		s\leqslant 2^{-n[R-\xi_{\mathrm{ind}}(q)]}.
	\end{equation}
	A feasible value of $s$ must satisfy both $s\leqslant 1$ and $s\leqslant 2^{-n[R-\xi_{\mathrm{ind}}(q)]}$. 
	Since the latter condition is equivalent to the type-II error constraint, we can get
	\begin{equation}
		S_{\mathrm{ind}}^{(n)}(q,R)=\min\left\{1,2^{-n[R-\xi_{\mathrm{ind}}(q)]}\right\}.
	\end{equation}
	If $R\leqslant\xi_{\mathrm{ind}}(q)$, the value of $2^{-n[R-\xi_{\mathrm{ind}}(q)]}$ is at least $1$, then $S_{\mathrm{ind}}^{(n)}(q,R)=1$.
	If $R>\xi_{\mathrm{ind}}(q)$, we have $S_{\mathrm{ind}}^{(n)}(q,R)=2^{-n[R-\xi_{\mathrm{ind}}(q)]}$.
	Taking the negative base-two logarithm and dividing by $n$, we can get
	\begin{equation}
		-\frac{1}{n}\log_2 S_{\mathrm{ind}}^{(n)}(q,R)=
		\begin{cases}
			0, & R\leqslant\xi_{\mathrm{ind}}(q),\\[2pt] R-\xi_{\mathrm{ind}}(q), & R>\xi_{\mathrm{ind}}(q).
		\end{cases}
	\end{equation}
	This equality holds for every $n$ and therefore also gives the claimed limit for individual PWF measurement strategies. 
	
	We next consider collective PWF measurements. 
	The proof of Theorem \ref{theorem 4} gives the following bounds
	\begin{equation}
		sr(q)^n\leqslant \beta_{\mathrm{col}}^{(n)}(q,s)\leqslant 3sr(q)^n.
	\end{equation}
	These bounds hold for every $n$ and every $s\in[0,1]$.
	To obtain an upper bound on $S_{\mathrm{col}}^{(n)}(q,R)$, consider any feasible $s$. 
	The lower bound on the type-II error probability implies
	\begin{equation}
		sr(q)^n\leqslant\beta_{\mathrm{col}}^{(n)}(q,s)\leqslant 2^{-nR}.
	\end{equation}
	Since $r(q)>0$, dividing by $r(q)^n$ gives $s\leqslant 2^{-nR}/r(q)^n$. 
	Together with $s\leqslant 1$, we can get
	\begin{equation}
		S_{\mathrm{col}}^{(n)}(q,R)\leqslant\min\left\{1,\frac{2^{-nR}}{r(q)^n}\right\}.
	\end{equation}
	Next, recall the strategy used in the proof of Theorem \ref{theorem 4}. 
	It correctly identifies $(\ket{S}\bra{S})^{\otimes n}$ with probability $1$ and has type-II error probability at most $3r(q)^n$. 
	Whenever this strategy identifies the input state as $(\ket{S}\bra{S})^{\otimes n}$, we retain this decision with probability $s$ and change it to $\sigma_q^{\otimes n}$ with probability $1-s$. 
	Consequently, the probability of correctly identifying $(\ket{S}\bra{S})^{\otimes n}$ decreases from $1$ to $s$, while the probability of incorrectly identifying $\sigma_q^{\otimes n}$ as $(\ket{S}\bra{S})^{\otimes n}$ is also multiplied by $s$ and is therefore at most $3sr(q)^n$. 
	Then we choose
	\begin{equation}
		s=\min\left\{1,\frac{2^{-nR}}{3r(q)^n}\right\}.
	\end{equation}
	This choice lies in $[0,1]$ and satisfies $s\leqslant 2^{-nR}/[3r(q)^n]$. 
	Therefore, the above strategy satisfies the constraint on the type-II error probability and correctly identifies $(\ket{S}\bra{S})^{\otimes n}$ with the chosen probability $s$. 
	Hence, the maximum probability of correctly identifying $(\ket{S}\bra{S})^{\otimes n}$ is at least
	\begin{equation}
		S_{\mathrm{col}}^{(n)}(q,R)\geqslant\min\left\{1,\frac{2^{-nR}}{3r(q)^n}\right\}.
	\end{equation}
	According to $r(q)=2^{-\xi_{\mathrm{col}}(q)}$, we have
	\begin{equation}
		\frac{2^{-nR}}{r(q)^n} =2^{-n[R-\xi_{\mathrm{col}}(q)]}.
	\end{equation}
	Combining the above results, we obtain
	\begin{equation}
		\min\left\{1,\frac{2^{-nR}}{3r(q)^n}\right\} \leqslant S_{\mathrm{col}}^{(n)}(q,R) \leqslant \min\left\{1,\frac{2^{-nR}}{r(q)^n}\right\}.
	\end{equation}
	Since 
	\begin{equation}
		\min\left\{1,\frac{2^{-nR}}{3r(q)^n}\right\}=\frac{1}{3}\min\left\{3,\frac{2^{-nR}}{r(q)^n}\right\}\geqslant \frac{1}{3}\min\left\{1,\frac{2^{-nR}}{r(q)^n}\right\},
	\end{equation}
	then for $R\leqslant\xi_{\mathrm{col}}(q)$, we have $2^{-nR}/r(q)^n \geqslant 1$ and $\min\{1,2^{-nR}/r(q)^n\}=1$. 
	For $R>\xi_{\mathrm{col}}(q)$, we have $2^{-nR}/r(q)^n<1$ and $\min\{1,2^{-nR}/r(q)^n\}=2^{-n[R-\xi_{\mathrm{col}}(q)]}$.
	Therefore, we have
	\begin{equation}
		\frac{1}{3}\,2^{-n\max\{0,R-\xi_{\mathrm{col}}(q)\}}\leqslant S_{\mathrm{col}}^{(n)}(q,R)\leqslant 2^{-n\max\{0,R-\xi_{\mathrm{col}}(q)\}}.
	\end{equation}
	Dividing by $n$ then gives
	\begin{equation}
		\max\{0,R-\xi_{\mathrm{col}}(q)\}\leqslant -\frac{1}{n}\log_2 S_{\mathrm{col}}^{(n)}(q,R)\leqslant \max\{0,R-\xi_{\mathrm{col}}(q)\}+\frac{\log_2 3}{n}.
	\end{equation}
	As $n\to\infty$, the difference between the upper and lower bounds
	tends to $0$. 
	This completes the proof.
\end{proof}

Theorem \ref{theorem 4} establishes the optimal average error exponent and the optimal Stein exponent achievable by collective PWF measurements, both of which are equal to $-\log_2 r(q)$. 
To quantify the extent to which collective measurements improve the exponential decay rate of the error probability, we compare this result with those achievable by individual PWF measurements and unrestricted measurements.

For the optimal individual PWF measurement, according to Theorem \ref{theorem 1}, the average error probability under equal prior probabilities is $\frac{1}{2}[(1+q)/2]^n$, while the minimum type-II error probability under the constraint that the probability of correctly identifying $(\ket{S}\bra{S})^{\otimes n}$ is at least $s$ is $s[(1+q)/2]^n$. 
Therefore, for any fixed $0<s\leqslant 1$, both error exponents are equal to $\log_2[2/(1+q)]$. 
For unrestricted measurements, projecting onto the $\ket{S}^{\otimes n}$ direction allows $(\ket{S}\bra{S})^{\otimes n}$ to be correctly identified with probability $1$, while reducing the probability of incorrectly identifying $\sigma_q^{\otimes n}$ as $(\ket{S}\bra{S})^{\otimes n}$ to $q^n$. 
The corresponding optimal error exponent is $-\log_2 q$. 
When $q=0$, the two input states are orthogonal and can be perfectly distinguished. 

\begin{figure}[H]
	\centering
	\includegraphics[width=0.6\linewidth]{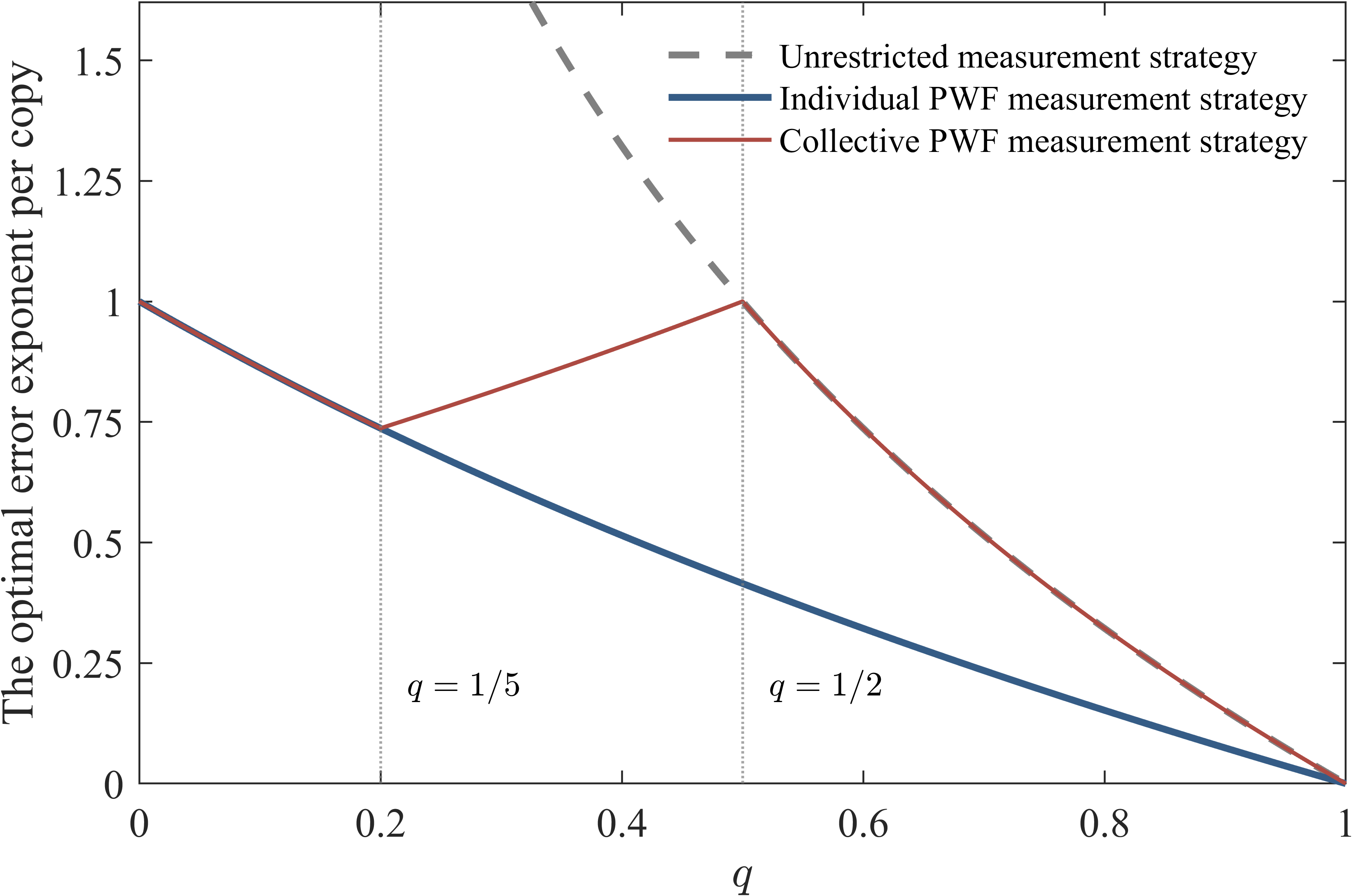}
	\caption{Optimal error exponents for discriminating $(\ket{S}\bra{S})^{\otimes n}$ from $\sigma_q^{\otimes n}$ as $n\to\infty$. For each of the three measurement classes, the optimal average error exponent under equal priors coincides with the optimal Stein exponent for every fixed $0<s\leqslant 1$. The blue and red curves represent individual and collective PWF measurement strategies, respectively, and the dashed gray curve represents unrestricted measurement strategy. The vertical dotted lines mark $q=1/5$ and $q=1/2$. The collective PWF exponent coincides with the individual PWF exponent for $0\leqslant q\leqslant 1/5$ and with the unrestricted exponent for $1/2\leqslant q\leqslant 1$.}
	\label{figure 2}
\end{figure}

Figure \ref{figure 2} shows the optimal error exponents of these three classes of measurements as functions of $q$. 
For $1/5<q<1$, the error exponent achievable by collective PWF measurements is strictly greater than that achievable by individual PWF measurements. 
Moreover, for $1/2\leqslant q<1$, collective PWF measurements attain the optimal error exponent achievable by unrestricted measurements.

Figure \ref{figure 2} shows the optimal error exponents achievable by individual and collective PWF measurement strategies, demonstrating that, within a certain parameter range, collective measurements allow the error probability to converge to $0$ more rapidly as the number of copies increases. 
To further understand this advantage, we examine the classical outcome distributions generated by the two input states under the same measurement. 
In quantum state discrimination, measurement outcomes provide the information used to identify the input state. 
Therefore, comparing the corresponding outcome distributions allows us to characterize the discrimination power of a given measurement.
We use the R\'enyi divergence to quantify the difference between these two outcome distributions. 
For a fixed number of copies, we determine the maximum divergence achievable by individual PWF measurement strategies and identify the parameter range in which collective PWF measurements can strictly exceed this value. 
We then investigate the relationship between the regularized R\'enyi divergence under collective PWF measurements and the optimal Stein exponent \cite{BHL+2020,YHK2026}. 
The measured R\'enyi divergence is obtained by optimizing the classical R\'enyi divergence \cite{VH2014} over the outcome distributions induced by a quantum measurement~\cite{BFT2017}. 
Here the optimization is restricted to the admissible measurement class, as in Ref. \cite{RSB2025}.

\begin{definition}[Measured R\'enyi divergence]
	Let $\rho$ and $\sigma$ be two states on the same system, and let $\mathcal{M}$ be a class of admissible measurements. 
	For each $\{M_z\}_z\in\mathcal{M}$, denote the two outcome distributions by $\mathbf{p}=(p_z)_z$ and $\mathbf{q}=(q_z)_z$, where
	\begin{equation}
		p_z=\mathrm{Tr}(\rho M_z), \qquad q_z=\mathrm{Tr}(\sigma M_z).
	\end{equation}
	For $0<\alpha<\infty$, the classical R\'enyi divergence \cite{R1961} is given by
	\begin{equation}
		D_\alpha(\mathbf{p}\|\mathbf{q})=
		\begin{cases}
			\displaystyle\frac{1}{\alpha-1}\log_2\sum_{z:p_z>0}p_z^\alpha q_z^{\,1-\alpha},& \alpha\neq1,\\[8pt]\displaystyle\sum_{z:p_z>0}p_z\log_2\frac{p_z}{q_z},& \alpha=1.
		\end{cases}
	\end{equation}
	For $\alpha\geqslant 1$, we set $D_\alpha(\mathbf{p}\|\mathbf{q})=+\infty$ if there exists an outcome $z$ such that $p_z>0$ and $q_z=0$. 
	If these two distributions have disjoint supports, the sum is $0$ and $D_\alpha(\mathbf{p}\|\mathbf{q})=+\infty$.
	
	The measured R\'enyi divergence associated with $\mathcal{M}$ is given by
	\begin{equation}
		D_\alpha^{\mathcal{M}}(\rho\|\sigma)=\sup_{\{M_z\}_z\in\mathcal{M}}D_\alpha(\mathbf{p}\|\mathbf{q}).
	\end{equation}
\end{definition}

When $\mathcal M$ is specified by a locality constraint between
parties, this construction gives the locally measured R\'enyi
divergence \cite{RSB2025}. 
Here we use the superscripts $\mathrm{ind}$ and $\mathrm{col}$ for individual PWF measurements and collective PWF measurements, respectively. 
For individual PWF measurement strategies, the outcome is taken to be the complete classical record of all measurement rounds, with subsequent measurements allowed to depend on the outcomes obtained in previous rounds. 
For collective PWF measurement strategies, the outcome is obtained from a PWF measurement acting jointly on all $n$ copies. 

\begin{proposition}\label{proposition 1}
	Let $0<\alpha<\infty$ and $0\leqslant q\leqslant 1$. 
	For every integer $n\geqslant 1$, we have
	\begin{equation}\label{individual measured renyi divergence}
		D_\alpha^{\mathrm{ind}}\left[(\ket{S}\bra{S})^{\otimes n}\middle\|\sigma_q^{\otimes n}\right]=n\log_2\frac{2}{1+q}.
	\end{equation}
	Moreover, for every integer $n\geqslant2$, we have
	\begin{equation}\label{finite copy renyi advantage}
		D_\alpha^{\mathrm{col}}\left[
		(\ket{S}\bra{S})^{\otimes n}\middle\|\sigma_q^{\otimes n}\right]>D_\alpha^{\mathrm{ind}}\left[(\ket{S}\bra{S})^{\otimes n}\middle\|\sigma_q^{\otimes n}\right]
	\end{equation}
	if and only if $1/5<q<1$.
\end{proposition}

\begin{proof}
	We first consider individual PWF measurements.
	According to Theorem \ref{theorem 1}, the complete outcome distributions generated by any adaptive individual PWF measurement strategy under the two input states can be reproduced by applying the same classical post-processing to the outcome records obtained by repeatedly performing a fixed single-copy PWF measurement. 
	Since classical post-processing cannot increase the R\'enyi divergence, repeating this fixed measurement achieves the optimal value of $D_\alpha^{\mathrm{ind}}$.
	By Table \ref{table 1}, for the input state $(\ket{S}\bra{S})^{\otimes n}$, each round gives outcome $0$ with probability $1$. 
	For the input state $\sigma_q^{\otimes n}$, each round gives outcome $0$ with probability $(1+q)/2$. 
	Since the input state is a product state and the same measurement is performed independently on each copy, the probability of obtaining outcome $0$ in every round is $[(1+q)/2]^n$.
	More generally, suppose that $\mathbf{p}$ assigns probability $1$ to a particular outcome and $\mathbf{q}$ assigns probability $b>0$ to the same outcome. 
	Then for $\alpha\neq1$, we obtain
	\begin{equation}\label{divergence of classical outcome}
		D_\alpha(\mathbf{p}\|\mathbf{q})=\frac{1}{\alpha-1}\log_2\left(1^\alpha b^{1-\alpha}\right)=-\log_2 b.
	\end{equation}
	For $\alpha=1$, we have $D_1(\mathbf{p}\|\mathbf{q})=\log_2(1/b)=-\log_2 b$. 
	Substituting $b=((1+q)/2)^n$ proves Eq. \eqref{individual measured renyi divergence}.
	
	We next prove the strict inequality in Eq. \eqref{finite copy renyi advantage}.
	Let $n\geqslant 2$ and $1/5<q<1$, consider the strategy constructed in Theorem \ref{theorem 3}. 
	Applying $\{\overline{E},\mathds{1}-\overline{E}\}$ to the first two copies and the fixed single-copy measurement defined in Eq. \eqref{optimal POVM} to each of the remaining $n-2$ copies. 
	If the first two copies give the outcome associated with $\overline{E}$ and every remaining copy gives outcome $0$, we set the input state to be $(\ket{S}\bra{S})^{\otimes n}$. 
	In all other cases, we set the input state to be $\sigma_q^{\otimes n}$. 
	For $n=2$, the decision depends only on the outcome of $\{\overline{E},\mathds{1}-\overline{E}\}$.
	This strategy identifies $(\ket{S}\bra{S})^{\otimes n}$ with probability $1$. 
	For the input state $\sigma_q^{\otimes n}$, the first two copies measurement give the outcome associated with $\overline{E}$ with probability $(1+2q^2)/3$, and the remaining copies all give outcome $0$ with probability $[(1+q)/2]^{n-2}$. 
	The type-II error probability of this strategy is given by
	\begin{equation}\label{value of bn}
		b_n=\frac{1+2q^2}{3}\left(\frac{1+q}{2}\right)^{n-2}.
	\end{equation}
	For $1/5<q<1$, we have
	\begin{equation}
		\left(\frac{1+q}{2}\right)^2-\frac{1+2q^2}{3}=\frac{(1-q)(5q-1)}{12}>0.
	\end{equation}
	Multiplying by the positive factor $((1+q)/2)^{n-2}$ gives $b_n<[(1+q)/2]^n$.
	Then we can get
	\begin{equation}
		\begin{aligned}
			D_\alpha^{\mathrm{col}}\left[(\ket{S}\bra{S})^{\otimes n}\middle\|\sigma_q^{\otimes n}\right] &\geqslant -\log_2 b_n \\&> -\log_2\left(\frac{1+q}{2}\right)^n \\&=D_\alpha^{\mathrm{ind}}\left[(\ket{S}\bra{S})^{\otimes n}\middle\|\sigma_q^{\otimes n}\right],
		\end{aligned}
	\end{equation}
	where the first inequality follows from the definition of measured R\'enyi divergence and Eq. \eqref{divergence of classical outcome}, the equality follows from Eq. \eqref{individual measured renyi divergence}.
	
	It remains to determine the values of $q$ for which equality holds. 
	For any collective PWF measurement $\{M_z\}_z$, let
	\begin{equation}
		p_z=\mathrm{Tr}\left[(\ket{S}\bra{S})^{\otimes n}M_z\right], \qquad q_z=\mathrm{Tr}(\sigma_q^{\otimes n}M_z).
	\end{equation}
	According to Lemma \ref{lemma 4}, applying the bound of $r(q)$ to each effect $M_z$ gives $q_z\geqslant r(q)^n p_z$. 
	Hence, whenever $p_z>0$, we have $q_z>0$ and $p_z/q_z\leqslant r(q)^{-n}$. 
	For $\alpha>1$, taking the logarithm and dividing by $\alpha-1$ gives $D_\alpha(\mathbf{p}\|\mathbf{q})\leqslant -n\log_2r(q)$. 
	For $0<\alpha<1$, dividing by $\alpha-1$ gives the same upper bound.
	For $\alpha=1$, averaging $\log_2(p_z/q_z)\leqslant -n\log_2r(q)$ with weights $p_z$ gives the same upper bound. 
	Taking the supremum over all collective PWF measurements, then for every $0\leqslant q\leqslant 1$, we have
	\begin{equation}\label{upper bound of measured divergence}
		D_\alpha^{\mathrm{col}}\left[(\ket{S}\bra{S})^{\otimes n}\middle\|\sigma_q^{\otimes n}\right]\leqslant -n\log_2 r(q).
	\end{equation}
	For $0\leqslant q\leqslant 1/5$, we have $r(q)=(1+q)/2$.
	Moreover, every individual PWF strategy is an admissible	collective PWF strategy. 
	So the two optimal divergences are therefore equal throughout this interval. 
	For $q=1$, the two inputs coincide, so every measurement produces identical outcome distributions and both divergences vanish. 
	This completes the proof.
\end{proof}

Proposition \ref{proposition 1} shows that, for $1/5<q<1$ and every $n\geqslant 2$, replacing the individual measurements on the first two copies by a collective measurement already gives a strict increase in the measured R\'enyi divergence. 
By Eq. \eqref{value of bn}, for fixed $q$, this replacement reduces the type-II error probability by a factor that is independent of $n$. 
The resulting increase in divergence is therefore independent of $n$, and its contribution per copy vanishes as $n\to\infty$.
To determine the optimal asymptotic divergence per copy, we give the following proposition.

\begin{proposition}
	Let $0<\alpha<\infty$ and $0\leqslant q\leqslant 1$, we have
	\begin{equation}
		\lim_{n\to\infty}\frac{1}{n}D_\alpha^{\mathrm{col}}\left[(\ket{S}\bra{S})^{\otimes n}\middle\|\sigma_q^{\otimes n}\right]=\xi(q),
	\end{equation}
	where $\xi(q)$ is given in Theorem \ref{theorem 4}. 
\end{proposition}

\begin{proof}
	Equation \eqref{upper bound of measured divergence} gives the upper bound on the collective measured divergence. 
	To obtain a lower bound, fix $n$ and choose the PWF measurement with type-I error probability $0$ used in the proof of Theorem \ref{theorem 4}, and denote its type-II error probability by $b$. 
	The construction gives $b\leqslant 3r(q)^n$. 
	Since this measurement identifies $(\ket{S}\bra{S})^{\otimes n}$ with probability $1$, Lemma \ref{lemma 4} also gives $b\geqslant r(q)^n>0$. 
	The two decision distributions are therefore $(1,0)$ and $(b,1-b)$, whose R\'enyi divergence is $-\log_2 b$ by Eq. \eqref{divergence of classical outcome}.
	Furthermore, since $b\leq3r(q)^n$, we have
	\begin{equation}
		-\log_2 b\geqslant-\log_2\left[3r(q)^n\right]=-n\log_2r(q)-\log_2 3.
	\end{equation}
	The optimal collective measured divergence is at least as large as the value achieved by this measurement. 
	Combining this lower bound with Eq. \eqref{upper bound of measured divergence} gives
	\begin{equation}
		-n\log_2r(q)-\log_2 3\leqslant D_\alpha^{\mathrm{col}}\left[(\ket{S}\bra{S})^{\otimes n}\middle\|\sigma_q^{\otimes n}\right]\leqslant -n\log_2r(q).
	\end{equation}
	Dividing by $n$ yields
	\begin{equation}
		-\log_2r(q)-\frac{\log_2 3}{n}\leqslant\frac{1}{n} D_\alpha^{\mathrm{col}}\left[(\ket{S}\bra{S})^{\otimes n}\middle\|\sigma_q^{\otimes n}\right]\leqslant -\log_2r(q).
	\end{equation}
	Both bounds converge to $\xi(q)=-\log_2r(q)$ as $n\to\infty$. 
	For $\alpha=1$, the limit is the regularized relative entropy measured by collective PWF measurements. 
	According to Theorem \ref{theorem 4}, the optimal Stein exponent is also $\xi(q)=-\log_2r(q)$ for every fixed lower bound $0<s\leqslant 1$ on the probability of correctly identifying $(\ket{S}\bra{S})^{\otimes n}$. 
	This completes the proof. 
\end{proof}

\section{Conclusions and discussions} 
In this paper, we have determined when collective PWF measurements outperform adaptive individual PWF measurements in discriminating the qutrit Strange state from the commuting state $\sigma_q$, where $q$ is the weight of $\sigma_q$ on the Strange state. 
For this pair of states, a fixed single-copy PWF measurement, followed by classical post-processing, can reproduce the outcome statistics of any adaptive individual strategy when repeated on each copy. 
This gives the exact individual optimum and allows a direct comparison with collective measurements on the same number of copies. 
We obtained the optimal trade-off between the two error probabilities for two copies. 
For every $n\geqslant 2$, collective PWF measurements achieve a strictly lower average error probability under equal prior probabilities if and only if $1/5<q<1$. 
Throughout this interval, it suffices to measure two copies jointly and the remaining copies individually. 
This result demonstrates that, even for two commuting quantum states, collective measurements can achieve a lower discrimination error probability than individual measurements when measurements are restricted. 
The same interval characterizes the strict advantage in the asymptotic error exponents. 
For collective PWF measurements, the optimal Stein exponent coincides with the optimal average error exponent under equal prior probabilities. 
For $1/5<q<1/2$, this exponent is strictly larger than the optimal exponent achievable by individual measurement strategies, but remains below the unrestricted optimum. 
For $1/2\leqslant q<1$, collective PWF measurements attain the unrestricted exponent. 
We also determined the strong converse exponents for both strategies and showed that, for every finite order $\alpha>0$, the regularized R\'enyi divergence measured under collective PWF measurements equals the optimal collective Stein exponent.

Our results raise several questions for further study. 
For other pairs of commuting states, when can collective PWF measurements strictly outperform adaptive individual PWF measurements on the same number of copies? 
Which properties of the state pair determine whether this advantage arises, and under what conditions can collective PWF measurements attain the optimal error exponent achievable with unrestricted measurements? 
It would also be interesting to determine how the collective advantage relates to the magic resources present in the two states and whether a suitable resource measure can quantify this advantage \cite{VMG+2014,HC2017,LOH2022,WL2023,WL+2026}. 
A further question concerns the number of copies that must be measured jointly to achieve the optimal error exponent. 
We have shown that measuring just two copies jointly suffices to obtain a strict finite-copy advantage. 
In the asymptotically optimal strategy constructed here, the number of copies measured jointly grows with the total number of copies. 
Can the same optimal error exponent be attained by dividing the input copies into blocks of fixed size, performing a collective PWF measurement within each block, and making a final decision based on the outcomes from all blocks? 
If so, does the minimum block size required depend on the parameter $q$?

\section*{Acknowledgments}
This paper was supported by National Natural Science Foundation of China (Grant No.12471437), Postgraduate Education Comprehensive Reform Research and Practice Project of Shaanxi Province in 2025 (Grant No. YJSZG2025062) and General Projects of Degree and Graduate Education Research in Shaanxi Province in 2026 (Grant No. SXGERC2026058).

\end{document}